\documentclass[journal,twoside,web]{ieeecolor}
\usepackage{generic}
\usepackage{cite}
\usepackage{amsmath,amssymb,amsfonts}
\usepackage{graphicx}
\usepackage{algorithm,algorithmic}
\usepackage{hyperref}
\hypersetup{hidelinks}
\usepackage{textcomp}
\def\BibTeX{{\rm B\kern-.05em{\sc i\kern-.025em b}\kern-.08em
    T\kern-.1667em\lower.7ex\hbox{E}\kern-.125emX}}
\usepackage{dblfloatfix}
\usepackage{cuted}
\usepackage{graphics}
\usepackage{epsfig}
\usepackage{mathptmx}
\usepackage{times}

\usepackage{amsthm}
\usepackage{booktabs}
\usepackage{multirow}
\usepackage{url}

\providecommand{\Require}{\REQUIRE}
\providecommand{\Ensure}{\ENSURE}
\providecommand{\State}{\STATE}

\providecommand{\If}{\IF}

\providecommand{\Else}{\ELSE}
\providecommand{\EndIf}{\ENDIF}

\providecommand{\For}{\FOR}

\providecommand{\EndFor}{\ENDFOR}

\providecommand{\While}{\WHILE}
\providecommand{\EndWhile}{\ENDWHILE}

\def\BibTeX{{\rm B\kern-.05em{\sc i\kern-.025em b}\kern-.08em
    T\kern-.1667em\lower.7ex\hbox{E}\kern-.125emX}}

\DeclareMathAlphabet{\mathcal}{OMS}{cmsy}{m}{n}

\newtheorem{assumptions}{Assumptions}
\newtheorem{theorem}{Theorem}

\newtheorem{definition}{Definition}

\newtheorem{remark}{Remark}

\begin{document}
\title{Learning Controllers for Unknown Linear Systems: A PAC-Bayes Framework}
\author{Yujia Luo, Ye Pu, Jonathan H. Manton, 
and Jingge Zhu
\thanks{
This manuscript has been submitted to IEEE
Transactions on Automatic Control.\\
Yujia Luo, Ye Pu, Jonathan H. Manton, and Jingge Zhu are with the
Department of Electrical and Electronic Engineering, The University of
Melbourne, Melbourne, VIC 3010, Australia
(e-mail: yujia.luo@student.unimelb.edu.au; ye.pu@unimelb.edu.au;
j.manton@ieee.org; jingge.zhu@unimelb.edu.au).}}
\maketitle

\begin{abstract}
This paper presents a PAC-Bayes framework for learning controllers for unknown stochastic linear discrete-time systems, covering both time-invariant and time-varying dynamics. The system parameters are drawn from fixed but unknown distributions, and the controller is learned directly from trajectory data. We derive data-dependent high-probability bounds on the expected performance of learned linear controllers, specifically addressing the challenge posed by the quadratic cost.
To tighten the resulting bounds and substantially improve the performance of the learned controllers, we further introduce an adaptive data-driven scheme that progressively refines the controller space.
The resulting algorithms can be implemented for both finite and infinite controller spaces, and applied to time-invariant as well as time-varying controller learning. 
To improve the sample efficiency of time-varying controller learning, we further develop a simplified learning algorithm. 
Numerical experiments show that the proposed learning algorithm is able to learn good controllers. Specifically, in the case where LQG with known system parameters is optimal, the learned controllers achieve comparable performance. The results also show that the proposed method can achieve significantly better performance than least-squares identification followed by LQG design.
\end{abstract}

\begin{IEEEkeywords}
PAC-Bayes control, stochastic linear systems, learning-based control, generalization bounds, data-dependent priors, adaptive prior learning, uncertain systems.
\end{IEEEkeywords}

\section{Introduction}
\label{sec:introduction}
\IEEEPARstart{T}{his} paper considers discrete-time linear systems with (possibly) time-varying dynamics over a finite time horizon $T$.
At each time step $t = 0, 1, \ldots, T-1$, the system evolves according to
\begin{equation}\label{eq:x-Ax-Bu-w}
    x(t+1) = A(t) x(t) + B(t) u(t) + w(t),
\end{equation}
where $A(t)$ and $B(t)$ are random matrices representing possibly time-varying system dynamics drawn from fixed distributions, and $x(t)$ is the state vector, $w(t)$ represents process noise.
If $A(t)=A$ and $B(t)=B$ for all $t$, the system simplifies to a time-invariant system, which is also considered in this paper.
The precise assumptions on these distributions are introduced in Section~\ref{sec:problem-formulaiton}.
Linear state-feedback controllers of the form
\begin{equation}\label{eq:u-kx}
    u(t) = K(t) x(t)
\end{equation}
are studied, where $K(t) $ denotes the feedback gain at each time step $t$. 
We assume $K(t)\in \mathcal K$, where the space $\mathcal K$ can be either finite or infinite.
Finite controller spaces arise naturally in settings where the controller
is selected from a predefined library, such as controller selection,
gain scheduling, or safety–critical control where only certified
controllers are allowed~\cite{pacbayescontrol1}.
In contrast, infinite controller spaces occur when the feedback gain $K$ is allowed to vary continuously, as in classical optimal control and LQG formulations~\cite{pacbayescontrol1,infinite1}.

In many practical scenarios, the system dynamics are unknown, making it necessary to learn suitable controllers from data~\cite{unknowndynamic}.
This has led to the development of learning-based control methods, which have been applied in areas such as robotics and power systems~\cite{learningbasedcontrol1,learningbasedcontrol2}.
Existing approaches include methods that first identify the system dynamics and then design a controller based on the learned model, as well as methods that learn controllers directly from data without explicitly constructing a system model~\cite{dean2020sample,williams1992simple,de2018multi}.
Despite their success, providing finite-sample performance guarantees for learned controllers remains challenging when the system dynamics are unknown.

When the system dynamics are unknown, we distinguish two common 
settings in learning-based control.
In the first setting, the system is fixed but unknown, and the 
goal is to learn a controller for that specific system from 
observed data (e.g., repeated trials on a particular bicycle). 
Representative approaches include adaptive control, system 
identification with certainty-equivalence control, and 
reinforcement learning for a single 
system~\cite{learningbasedcontrol2,adaptivecontrol1,adaptivecontrol2}.
In the second setting, the system parameters are randomly drawn 
from an underlying distribution (e.g., bicycles produced by the 
same manufacturing process), and the goal is to learn a controller 
that performs well on new systems drawn from the same distribution. 
The objective is to learn a controller that generalizes from 
the observed systems to unseen 
ones~\cite{hallak2015contextual,peng2018sim}.

This paper focuses on the second setting and studies learning-based control for stochastic linear systems whose dynamics are drawn from an unknown distribution. We have two objectives. First, we derive a finite-sample upper bound on the generalization error (defined precisely in Section~\ref{sec:problem-formulaiton}) for any learned distribution over controllers, thereby bounding the gap between the empirical cost on training trajectories and the expected cost on future systems drawn from the same distribution. Second, we develop a practical procedure for learning a controller directly from trajectory data generated by unknown system matrices.

A natural tool for performance guarantees is the PAC-Bayesian framework~\cite{c1}, which provides generalization bounds for randomized learning algorithms under unknown data distributions.
In a standard learning setting, given a training dataset
$\mathcal{S}=\{x_i\}_{i=1}^{n}$ sampled i.i.d. from an unknown distribution
$\mathcal{D}$, a hypothesis $h\sim P$ is sampled according to a
distribution $P$ over a hypothesis space $\mathcal{H}$.
The loss function $\ell(h,x)$ quantifies the loss incurred by hypothesis $h$
on sample $x$, and the expected loss
$
L(P):=\mathbb{E}_{h\sim P}\mathbb{E}_{x\sim\mathcal{D}}[\ell(h,x)]
$
is bounded in terms of its empirical loss
$
\hat{L}(P):=\frac{1}{n}\sum_{i=1}^{n}\mathbb{E}_{h\sim P}[\ell(h,x_i)].
$
Specifically, PAC-Bayes bounds yield, with probability at least $1-\delta$,
an inequality of the form
\begin{equation*}
L(P)
\leq
\hat{L}(P)
+
\epsilon\!\left(
\mathrm{KL}(P\|P_0),\,n,\,\delta
\right),
\end{equation*}
where $P_0$ is a data-independent prior distribution over the hypothesis
space $\mathcal{H}$, and $\epsilon(\cdot)$ denotes a complexity term
associated with the particular PAC-Bayes bound being used.
Its exact form varies across different bounds and typically depends on the
KL divergence, the sample size $n$, and the confidence parameter
$\delta$~\cite{c1}.
Importantly, the PAC-Bayes bound holds for an arbitrary posterior distribution
$P$. Therefore, $P$ can be selected based on the training data while
retaining the performance guarantee.

PAC-Bayesian bounds can provide generalization guarantees from i.i.d. samples without explicit knowledge of the underlying distribution $\mathcal{D}$. They provide computable, non-asymptotic guarantees that relate the expected cost to its empirical estimate and a KL-divergence complexity term. These properties make PAC-Bayesian analysis suitable for data-driven control with unknown dynamics and disturbances.
However, applying classical PAC-Bayesian analysis to our control setting is not straightforward. The distribution of the trajectory data depends on the controller, since each controller induces its own closed-loop dynamics. This dependence must be addressed when deriving valid performance guarantees.

In this work, we develop a stochastic learning algorithm that 
maps observed trajectories to a distribution $P$ over controller 
gains by minimizing the PAC--Bayes upper bound.

Recent work has applied PAC-Bayes techniques to control design, particularly in settings where candidate controllers are evaluated using data collected under different operating conditions and their performance on unseen scenarios is certified. Majumdar and Goldstein~\cite{pacbayescontrol1} proposed a PAC-Bayes controller synthesis method that provides generalization guarantees for policies applied to novel environments in robotic control tasks. PAC-Bayes methods have also been studied in co-adaptive human--robot interaction, where controllers adapt to human partners through latent representations~\cite{paclearning1}. More recently, PAC-Bayes ideas have been combined with conformal prediction to support formal verification and safety-oriented guarantees for learning-enabled autonomous systems~\cite{paclearning2}. More closely related to our setting, Boroujeni \emph{et al.} developed a PAC-Bayesian framework for optimal control that explicitly incorporates stability guarantees~\cite{pacbayescontrol2}.

Despite these advances, two gaps remain.
First, many existing PAC-Bayes control results rely on known models or strong structural information, whereas PAC-Bayes can, in principle, support controller learning and performance guarantees directly from trajectory data without an explicit identification step.
Second, many classical PAC-Bayes bounds assume bounded loss functions, whereas quadratic control costs can be unbounded under sub-Gaussian disturbances. Extending PAC-Bayesian analysis to this setting is therefore important for control applications.
The present work addresses both gaps by developing PAC-Bayes bounds for quadratic control costs under sub-Gaussian disturbances and by enabling controller learning and performance guarantees for unknown systems directly from trajectory data.

A preliminary version of this work was presented at the
2026 IFAC World Congress \cite{luo2026pac}.
This paper revises the PAC--Bayes bounds and their proofs 
and extends them to time-varying systems and controllers.
We introduce an adaptive data-dependent prior strategy, 
develop a simplified sequential learning algorithm, and 
provide numerical experiments.

\subsection{Contributions}
\begin{itemize}
\item We first derive a PAC-Bayes bound for controller learning over a finite controller space and then extend the result to bounded continuous controller spaces. Unlike existing approaches, the proposed bounds accommodate unbounded quadratic costs without requiring the cost function to be bounded or normalized.

\item Based on the proposed bounds, we develop learning algorithms for both finite and infinite controller spaces. The algorithms apply to both time-invariant and time-varying controllers. Since the time-varying case generally has higher computational complexity, we further develop a simplified learning algorithm with reduced computational and data requirements. We also introduce a data-dependent prior strategy that adaptively refines the controller space, helps tighten the PAC-Bayes bound, and can improve the performance of the learned controller.

\item We conduct numerical experiments on unknown stochastic linear discrete-time systems. In the special case where LQG is optimal and has access to the true system matrices, the learned controller achieves expected costs comparable to those of the LQG controller, despite having no knowledge of the true dynamics. 
We also compare the proposed method with a model-based approach that first estimates the system dynamics using least squares and then computes stage-wise feedback gains through local LQG design. The numerical results show that the proposed method can achieve significantly better performance than this approach.
\end{itemize}

\subsection{Notation}
For a distribution $\mathcal D$, $\mathcal D^m$ denotes its $m$-fold
product distribution. We use $\mathbb E$ and $\mathbb P$ for
expectation and probability. The norms $\|x\|$ and $\|x\|_2$ are
Euclidean for vectors, whereas $\|A\|$ and $\|A\|_F$ denote the
spectral and Frobenius norms of a matrix, respectively.
For a square matrix $A$, $r_A:=\max_i|\lambda_i(A)|$ denotes its
spectral radius, with $\|A\|=r_A$ if $A$ is symmetric.
For probability measures $P$ and $P_0$, $\mathrm{KL}(P\Vert P_0)$
denotes the Kullback--Leibler divergence, with
$\mathrm{KL}(P\Vert P_0)=+\infty$ if $P\not\ll P_0$.
We use $\delta_x$ for the Dirac measure at $x$ and $p_{X\mid Y}$
for the conditional density of $X$ given $Y$.
The notation $\operatorname{Beta}(a,b)$ denotes the Beta distribution
with density $f(z)=z^{a-1}(1-z)^{b-1}/\mathrm{B}(a,b)$
for $0<z<1$, where $\mathrm{B}(a,b)$ is the Beta function.

\section{Problem formulation}
\label{sec:problem-formulaiton}

\subsection{System model and quadratic cost}
Consider the system~\eqref{eq:x-Ax-Bu-w}-\eqref{eq:u-kx}, with $x{(t)} \in \mathbb{R}^{d_x}$, $ t= 0,\cdots,T-1$, $u{(t)} \in  \mathbb{R}^{d_u}$ and $w(t)\in \mathbb{R}^{d_x}$.
The initial state $x{(0)}$ is assumed to be $\mathbf{0} \in\mathbb{R}^{d_x}$ throughout this paper. The time horizon is fixed to be $T$.
The system parameters $(A(0),\cdots , A(T-1))\in \mathbb{R}^{{d_x}\times{d_x}\times T}$ and $(B(0),\cdots , B(T-1))\in \mathbb{R}^{{d_x}\times{d_u}\times T}$ are random matrices drawn from unknown but fixed distributions $\mathcal{D}_A$, $\mathcal{D}_B$ respectively, with $\mathcal{D}_A := \mathcal{D}_{A(0),\ldots,A(T-1)}$ and $\mathcal{D}_B := \mathcal{D}_{B(0),\ldots,B(T-1)}$, denoting the joint distributions over time, and their realizations are not available for observation.
The sequence $\{w{(t)}\}_{t=0}^{T-1}$ with $w(t)\in \mathbb{R}^{d_x}$ represents process noise, drawn i.i.d. from the unknown but fixed distribution $\mathcal{D}_w$.
In Section~\ref{sec:finite} we introduce additional boundedness and tail assumptions on $(\mathcal D_A,\mathcal D_B,\mathcal D_w)$ that are needed for our theoretical analysis.
Let $\mathcal{K} \subseteq \mathbb{R}^{d_u \times d_x}$ denote a time-invariant controller space. For time-varying controllers, the full controller space is defined as a Cartesian product of the stage-wise spaces below.

Applying a specific sequence of controller $(K(0),\cdots, K(T-1))$ to a randomly chosen system produces a random trajectory $x{(1)},\cdots,x{(T)}$ which we denote by the random variable $X_K = (x{(1)},\cdots,x{(T)})\subset \mathbb{R}^{{d_x}\times T}$. Specifically, $X_K$ is obtained by sampling $(A(0),\cdots , A(T-1)) \sim \mathcal{D}_A$, $(B(0),\cdots , B(T-1)) \sim \mathcal{D}_B$, and a noise sequence $w(t) \overset{\text{i.i.d.}}{\sim} \mathcal{D}_w$ for $t=0,\dots,T-1$, and evolving system~\eqref{eq:x-Ax-Bu-w}-\eqref{eq:u-kx}.
This procedure induces a probability measure over trajectories, denoted by $P_{X_K}$.

In a typical LQG framework, the cost is defined as
\begin{align}\label{eq:J_KAB}
    J(K;A,B)
    := & \mathbb{E}_{W}\Bigg[
        \sum_{t=0}^{T-1} \bigl( x(t)^\top Q x(t) + u(t)^\top R u(t) \bigr)\notag\\        
        &+ x(T)^\top Q x(T)
    \Bigg],
\end{align}
where the expectation is over the noise sequence, defined as $W :=(w{(0)},\cdots,w{(T-1)})$, and $Q \succeq 0$ and $R \succ 0$ are weighting matrices on the state and control input.

In our setup where $(A(0),\cdots , A(T-1))$ and $(B(0),\cdots , B(T-1))$ are random, the expected cost with respect to these system parameters is defined as
\begin{equation*}\label{eq:C_over_AB}
    C(K) := \mathbb{E}_{(A(0),\cdots , A(T-1)) \sim \mathcal{D}_A,\; (B(0),\cdots , B(T-1)) \sim \mathcal{D}_B} J(K;A,B),
\end{equation*}
which can be equivalently written as
\begin{equation}\label{eq:C_over_XK}
    C(K) = \mathbb{E}_{X_K \sim P_{X_K}} \bigl[ C_\text{q}(K,X_K) \bigr],
\end{equation}
where we define 
\begin{align}\label{eq: quadratic cost}
    C_\text{q}(K,X_K) &:= \sum_{t=0}^{T-1}  \left[ x{(t)}^\top Q x{(t)} + (K{(t)}x{(t)})^\top R (K{(t)}x{(t)}) \right]\notag\\& + x{(T)}^\top Q x{(T)}
\end{align} 
with the understanding that the randomness of $X_K$ is induced by random $(A(0),\cdots , A(T-1))$, $(B(0),\cdots , B(T-1))$ and noise sequence $W$ as described above.

In this work, we consider a stochastic learning algorithm that maps the
training dataset to a learned controller $K$. Here, $K$ denotes either a time-invariant
controller or, in the time-varying case, a controller sequence
$K := (K(0), \ldots, K(T-1))$ over the time horizon.
Equivalently, the algorithm first outputs a data-dependent distribution $P$
over the controller space $\mathcal K$, from which the learned controller is
selected as $K\sim P$.
Under this formulation, the expected cost of the learned controller distribution is defined as
\begin{equation}\label{eq:ultimate_cost}
    \bar C(P) := \mathbb{E}_{K \sim P} \bigl[ C(K) \bigr].
\end{equation}

In the PAC-Bayes literature, $\bar C(P)$ is termed the \emph{Gibbs expected cost}~\cite{c3}.
\begin{remark}[Time-invariant system as a special case]\label{remark:time-invariant}
Recall that in the time-varying setting we define
$
\mathcal{D}_A := \mathcal{D}_{A(0),\ldots,A(T-1)}.
$
The time-invariant case corresponds to the situation where
$\mathcal D_A$ is supported on the diagonal set
$
\{(A(0),\ldots,A(T-1)) : A(0)=\cdots=A(T-1)\}.
$
Equivalently,
$
\mathbb P\!\left(A(0)=\cdots=A(T-1)\right)=1.
$
If the joint distribution admits a density (or pmf),
denoted by
$
p_{A(0),\ldots,A(T-1)},
$
then by the chain rule we may write
\begin{align*}
&p_{A(0),\ldots,A(T-1)}(a_0,\ldots,a_{T-1})\\
&=
p_{A(0)}(a_0)
\prod_{t=1}^{T-1}
p_{A(t)\mid {A(0),\cdots,A(t-1)}}(a_t \mid {a_0,\cdots,a_{t-1}}).
\end{align*}
Time invariance is obtained when the conditional distribution degenerates to a point mass at $a_0$, i.e.,
\[
\begin{aligned}
&p_{A(t)\mid {A(0),\cdots,A(t-1)}}
(a_t \mid {a_0,\cdots,a_{t-1}})\\
&\qquad=\delta_{a_0}(a_t),\quad t=1,\ldots,T-1,
\end{aligned}
\]
which enforces identical matrices across all time steps.
An analogous construction applies to $\mathcal D_B$.
\end{remark}

\subsection{Data-generating process and assumptions required for the theorems}\label{subsec:data-generating}
We assume that only trajectory data are available to the learning algorithm. The dataset is generated as follows.

\textbf{Data-generating process.} Conditioning on a fixed controller sequence $K=(K(0),\cdots, K(T-1))$, we assume that $n$ independent realizations $\{(A(0)^{(i)},\cdots , A(T-1)^{(i)}),(B(0)^{(i)},\cdots , B(T-1)^{(i)})\}_{i=1}^n$ are obtained by sampling from unknown distributions $\mathcal{D}_A$ and $\mathcal{D}_B$. Similarly, we assume the noise sequences $\{w{(t)}^{(i)}\}^{i=1,\cdots,n}_{t=0,\cdots,T-1}$ are generated i.i.d. from a fixed but unknown distribution $\mathcal D_w$. Then $n$ samples of the trajectories $\{X_K^{(i)}\}_{i=1}^n$ can be generated, where each matrix $X_K^{(i)} = (x{(1)}^{(i)},\cdots,x{(T)}^{(i)})\in \mathbb{R}^{{d_x}\times T}$ represents one trajectory. We define the empirical quadratic cost for a controller $(K(0),\cdots, K(T-1))$ as
\begin{equation}\label{eq: empirical cost}
    \hat{C}(K) := \frac{1}{n}\sum_{i=1}^n C_q (K,X_K^{(i)}),
\end{equation}
where $C_q$ is defined in \eqref{eq: quadratic cost}.
We next give the definition of a sub-Gaussian random variable.
\begin{definition}[Sub-Gaussian random variable~\cite{subgaussian}]\label{def:sub-Gaussian}
A real-valued random variable $V$ is called $\sigma^2$-sub-Gaussian if there exists a finite constant $\sigma^2 > 0$ such that for all $\lambda \in \mathbb{R}$,
\begin{equation*}
    \mathbb{E}\bigl(e^{\lambda [V-\mathbb{E}(V)]}\bigr)
    \le e^{\sigma ^2 \lambda^2/2}.
\end{equation*}
\end{definition}
This notion extends naturally to random vectors by requiring all one-dimensional projections to be sub-Gaussian.
\begin{definition}[Sub-Gaussian random vector~\cite{subgaussian2}]\label{def:sub-Gaussian vector}
Let $\sigma > 0$. A random vector $V = (V_{1}, \ldots, V_{d}) \in \mathbb{R}^d$
is called $\sigma^2$-sub-Gaussian if for any unit vector
$U \in \mathbb{R}^d$ with $\|U\|_2 = 1$, the random variable $U^\top V$
is $\sigma^2$-sub-Gaussian.
\end{definition}
To derive a computable PAC-Bayes bound, the following assumptions are imposed on the system~\eqref{eq:x-Ax-Bu-w}.

\begin{assumptions}\label{assumption}
There exist known constants $a_1,a_2,b_1,b_2 \in \mathbb{R}$ and $\sigma_w^2>0$, such that:
\begin{itemize}
    \item $(A(0),\cdots , A(T-1)) \sim \mathcal  D_A$, $(B(0),\cdots , B(T-1)) \sim \mathcal  D_B$ and for $t=0,\cdots, T-1$
    \[
    \begin{aligned}
        \mathbb{P}\bigl(a_1 \le A(t)_{ij} \le a_2\bigr)&=1,\\
        \mathbb{P}\bigl(b_1 \le B(t)_{ij} \le b_2\bigr)&=1,
        \qquad \forall\,i,j.
    \end{aligned}
    \]
    \item $W=(w(0),\cdots,w(T-1))$ is an i.i.d.\ sequence with
$w(t)\sim\mathcal D_w$, where
$
w(t)=(w_1(t),\ldots,w_{d_x}(t))^\top,
$
and the scalar coordinates $w_k(t)$ are independent,
zero-mean, and $\sigma_w^2$-sub-Gaussian.
The disturbances are independent of the system matrices.
\end{itemize}
\end{assumptions}

\subsection{Control objectives}\label{subsec:control-objectives}
We consider two cases in our study:
\begin{itemize}
    \item \textbf{Case 1 (Finite controller space).}  
We first consider the time-invariant case. Let
\[
\mathcal K := \{K_1,\ldots,K_L\}
\]
denote the finite controller space, where $L := |\mathcal K|$.
In this case, the same controller $K \in \mathcal K$ is applied at all time steps.
For the time-varying case, for each time step $t = 0,\ldots,T-1$, let
\[
\mathcal K_t := \{K_{t,1}, \ldots, K_{t,L_t}\}
\]
denote the finite controller space at time $t$, where $L_t := |\mathcal K_t|$.

The time-varying controller space is defined as
\[
\mathcal K := \prod_{t=0}^{T-1} \mathcal K_t,
\]
where $\prod_{t=0}^{T-1} \mathcal K_t$ denotes the Cartesian product
\begin{equation*}
\prod_{t=0}^{T-1} \mathcal K_t
:=
\left\{
(K(0),\ldots,K(T-1))
:
K(t) \in \mathcal K_t,\ \forall t
\right\}.
\end{equation*}
The cardinality of $\mathcal K$ is therefore
 $    
|\mathcal K| = \prod_{t=0}^{T-1} L_t.
$
For notational simplicity, we denote
$L := |\mathcal K|.$
Since $\mathcal K$ is finite, it can be written as
\[
\mathcal K = \{K_1,\ldots,K_L\},
\]
which corresponds to an arbitrary but fixed enumeration of all elements in $\mathcal K$.\footnote{
For example, if $T=2$ and
$\mathcal K_0 = \{K_{0,1},K_{0,2}\}$,
$\mathcal K_1 = \{K_{1,1},K_{1,2}\}$,
then
\[
\mathcal K
=
\mathcal K_0 \times \mathcal K_1
=
\{
(K_{0,1},K_{1,1}),
(K_{0,1},K_{1,2}),
(K_{0,2},K_{1,1}),
(K_{0,2},K_{1,2})
\},
\]
and hence $L=4$.
}
\item \textbf{Case 2 (Infinite controller space).}
    We first consider the time-invariant case. Let
    \[
    \mathcal K \subseteq \mathbb{R}^{d_u \times d_x}
    \]
    denote an infinite space of time-invariant controllers. In this case, the
    same controller $K \in \mathcal K$ is applied at all time steps.

    For the time-varying case, for each time step $t = 0,\ldots,T-1$, let
    \[
    \mathcal K_t \subseteq \mathbb{R}^{d_u \times d_x}
    \]
    denote an infinite controller space at time $t$.
    The time-varying controller space is defined as
    \[
    \mathcal K := \prod_{t=0}^{T-1} \mathcal K_t.
    \]
    An element of $\mathcal K$ is a controller sequence
    $K := (K(0),\ldots,K(T-1))$, where $K(t)\in\mathcal K_t$ for each $t$.
\end{itemize}

Our objective is to learn a controller from trajectory data generated by unknown systems.
We consider a stochastic learning algorithm that maps the training dataset $\mathcal S$ to a learned controller $K$.
Within the PAC-Bayes framework, this procedure is characterized by a data-dependent distribution $P$ over $\mathcal K$.

A natural objective is to choose $P$ to minimize the expected cost:
$
\min_{P} \, \bar C(P).
$
However, since $\mathcal D_A$, $\mathcal D_B$, and $\mathcal D_w$ are unknown, $\bar C(P)$ is not computable and therefore cannot be optimized directly.

The PAC-Bayes approach serves two main purposes.
\begin{itemize}
    \item \textbf{Objective 1 (theoretical guarantees):}
    to provide a computable, data-dependent upper bound on $\bar{C}(P)$ that provides a performance guarantee for any given controller distribution $P$.

    \item \textbf{Objective 2 (controller learning algorithm):}
    based on the derived PAC-Bayes bound, we aim to develop a data-driven learning objective which, given only a finite set of observed trajectories, yields a learned distribution $P$ over controllers.
\end{itemize}

\section{Finite controller space}
\label{sec:finite}
Consider a finite controller space $\mathcal K=\{K_1,\ldots,K_L\}$.
Here, each $K_j$ denotes either a time-invariant controller or a complete
time-varying controller sequence over the horizon, as described in Section~\ref{subsec:control-objectives}. 
A dataset 
$\mathcal S=\{X_{K_j}^{(i)}\}_{j=1,\ldots,L}^{i=1,\ldots,n}$ 
is generated according to the data-generating process described in
Section~\ref{subsec:data-generating}. 
Under Assumptions~\ref{assumption}, for each $K_j$, the sequences
$\{X_{K_j}^{(i)}\}_{i=1}^n$ are i.i.d.
Let $P$ be any probability mass function on $\mathcal K$, with coordinates
$P_j=P(K_j)$, $j=1,\ldots,L$. 
In Subsection~\ref{sec:algorithm-finite}, we propose algorithms for obtaining
$P$.

\subsection{PAC-Bayes bound for a finite controller space}
Define the \textit{Gibbs empirical cost} for a controller distribution $P$ as
\[
\tilde{C}(P):=\mathbb{E}_{K\sim P}[\hat C(K)]=\sum_{j=1}^L P_j\,\hat C(K_j),
\]
where $\hat C(K)$ is defined in \eqref{eq: empirical cost}.  In this case, the expression can be explicitly written as 
\[
\tilde{C}(P)=\sum_{j=1}^L P_j\,[\frac{1}{n}\sum_{i=1}^n C_q (K_j,X_{K_j}^{(i)})].
\]
The following theorem is hereby proposed.
\begin{theorem}[PAC-Bayes bound for finite controller space]
\label{theorem: PAC-Bayes Bound for Controllers}
Consider the system \eqref{eq:x-Ax-Bu-w}--\eqref{eq:u-kx} under the stated Assumptions~\ref{assumption}.
Given the finite controller space $\mathcal K=\{K_1,\dots,K_L\}$ defined in Section~\ref{sec:problem-formulaiton} (Case 1), where each $K_j$ is either a time-invariant controller or a time-varying controller sequence, generate the dataset $\mathcal{S} =\{X_{K_j}^{(i)}\}^{i=1,\dots,n}_{j=1,\dots,L}$ according to the data-generating process.
For a controller $K\in\mathcal K$, define
$\rho_A=d_x\max\{|a_1|,|a_2|\}$ and
$\rho_B=\sqrt{d_xd_u}\max\{|b_1|,|b_2|\}$, where
$a_1,a_2,b_1,b_2$ are specified in Assumptions~\ref{assumption}, and let
$\rho_Z(K):=\max_{t=0,\dots,T-1}
\bigl(\|Q\|_F+\|K(t)\|^2\|R\|_F\bigr)$, $
\rho_M(K):=\max_{t=0,\dots,T-1}
\bigl(\rho_A+\rho_B\|K(t)\|\bigr).$
For $t=0,\dots,T-1$, let
$Z_t:=Q+K(t)^\top RK(t)$ and $Z_T:=Q$.
In the time-invariant case, $K(t)=K$ for all $t$.
For $0\le i\le j\le T-1$, define
\begin{equation}\label{eq:cost-sij}
s_{ij}(K):=\sum_{t=j+1}^{T}\rho_M(K)^{2t-i-j-2}.
\end{equation}
For $i=0,\dots,T-1$, define
\begin{equation}\label{eq:trace-tau}
\tau_i(K):=\operatorname{tr}(Z_{i+1})
+\sum_{t=i+2}^{T}\|Z_t\|\rho_M(K)^{2(t-i-1)}.
\end{equation}
Define the constant $B_{\mathrm{cost}}$ as in~\eqref{eq:Bcost}.
\begin{figure*}[!tb]
\begin{equation}\label{eq:Bcost}
B_{\mathrm{cost}}
:=\sigma_w^2\sqrt{
\sup_{K\in\mathcal K}
\left[
\left(\sum_{i=0}^{T-1}\tau_i(K)\right)^2
+256\sum_{i=0}^{T-1}\tau_i(K)^2
+256\rho_Z(K)^2
\sum_{0\le i<j\le T-1}s_{ij}(K)^2
\right]}.
\end{equation}
\end{figure*}

Let $P_0$ be any data-independent distribution over $\mathcal K$ and
$\Omega\subset(0,+\infty)$ be a data-independent finite set. Define
\begin{equation}\label{eq: gamma}
\Gamma=\Omega\cap\Biggl(0,\,
\frac{n}{8\sigma_w^2\displaystyle\sup_{K\in\mathcal K}
\max\!\left\{\begin{array}{c}
\max_i\tau_i(K),\\[-2pt]
\sqrt2\rho_Z(K)\sqrt{\sum_{i<j}s_{ij}(K)^2}
\end{array}\right\}}\Biggr).
\end{equation}
For any distribution $P$ over $\mathcal K$, write
$P_j=P(K_j)$, and recall that $\bar C(P)$ is defined
in~\eqref{eq:ultimate_cost}. Let
$\tilde C(P)=\sum_{j=1}^{L}P_j\hat C(K_j)$,
where $\hat C(K_j)$ is defined in~\eqref{eq: empirical cost}.
Assume that $\Gamma$ is nonempty. Then, for every $\delta\in(0,1)$,
\begin{align}
&\mathbb P\!\left(\forall P,\ \forall\lambda\in\Gamma:\right.\notag\\
&\left.\quad\bar C(P)\le\tilde C(P)
+\frac{\lambda B_{\mathrm{cost}}^2}{8n}
+\frac{KL(P\Vert P_0)+\ln\frac{\operatorname{card}(\Gamma)}{\delta}}{\lambda}
\right)\notag\\
&\ge1-\delta.
\label{eq: PAC-Bayes Bound for Finite Controllers}
\end{align}
\end{theorem}
Notice that this theorem holds for both time-varying and time-invariant systems, as discussed in Remark~\ref{remark:time-invariant}.
\begin{remark}[Time-invariant system as a special case]
Suppose that $A(0)=\cdots=A(T-1)=A$ and $B(0)=\cdots=B(T-1)=B$ almost surely.
Then the time-invariant setting is a special case of Theorem~\ref{theorem: PAC-Bayes Bound for Controllers}, and all conclusions of the theorem remain valid.
\end{remark}
The bound in~\eqref{eq: PAC-Bayes Bound for Finite Controllers} controls the Gibbs expected cost $\bar C(P)$ by the expected empirical cost $\tilde C(P)$ and a complexity term depending on $B_{\mathrm{cost}}$, $n$, and $\mathrm{KL}(P\|P_0)$.
Unlike classical bounded-cost PAC-Bayes bounds, which often require scaling the loss to $[0,1]$, our bound applies directly to the quadratic control cost.
This is enabled by a moment-generating function (MGF) bound 
for the quadratic trajectory cost, replacing the 
bounded-cost assumption.
Following~\cite{c1}, we introduce a finite set $\Gamma$ for $\lambda$. This permits post-data comparison over $\lambda\in\Gamma$ without invalidating the guarantee, instead of fixing a single value in advance.

\begin{proof}[Proof of Theorem~\ref{theorem: PAC-Bayes Bound for Controllers}]
The main difficulty is to bound the MGF of the unbounded
quadratic trajectory cost. We separate the quadratic cost
into diagonal and cross terms.
For the diagonal terms, we use spectral decomposition
and H\"older's inequality.
For the cross terms, we use a random partition and
conditional expectations.
Finally, we combine these MGF bounds using the
Cauchy--Schwarz inequality and account for the randomness
of the system matrices using Hoeffding's lemma. We now present the detailed proof.

For brevity, in this proof, we write $A=(A(0),\ldots,A(T-1))$ and $B=(B(0),\ldots,B(T-1))$.
From~\eqref{eq:x-Ax-Bu-w}, \eqref{eq:u-kx}, and
\eqref{eq: quadratic cost}, the quadratic cost can be
expressed as a function of $(K,A,B,W)$.
In particular, the Gibbs expected quadratic cost satisfies
\[
\mathbb E_K\mathbb E_{X_K}[C_q(K,X_K)]
=\mathbb E_K\mathbb E_{A,B,W}[C_q(K,X_K)].
\]
First, the generalization gap under $P$ is defined as
\[
G:=\bar C(P)-\tilde C(P)
=\sum_{j=1}^{L}P_j\bigl(C(K_j)-\hat C(K_j)\bigr).
\]
Following~\cite{c3}, we apply the Donsker--Varadhan
variational inequality to upper bound the generalization
gap between the Gibbs expected and Gibbs empirical costs.
For any $\lambda>0$, it holds that
\begin{equation}\label{eq:thm-1}
G\le\frac1\lambda\left\{KL(P\Vert P_0)
+\ln\!\left(\sum_{j=1}^{L}P_{0j}e^{\lambda[C(K_j)-\hat C(K_j)]}\right)\right\}.
\end{equation}
In the subsequent proof, $\hat C(K_j)$, defined in
\eqref{eq: empirical cost}, denotes the empirical cost
computed from the sampled realizations of $A,B,W$
for controller $K_j$.
Let $\hat C'(K_j)$ denote the empirical cost computed from
independent copies of these realizations, denoted by $A',B',W'$.
As in~\cite{c3}, consider
$
f(A,B,W):=\sum_{j=1}^{L}P_{0j}e^{\lambda[C(K_j)-\hat C(K_j)]},
$
where $(A,B,W)$ denotes the realizations used to generate the full dataset.
By Markov's inequality, for any $\delta\in(0,1)$,
\[
\mathbb P\left(f(A,B,W)\le\frac1\delta\mathbb E_{A',B',W'}f(A',B',W')\right)\ge1-\delta.
\]
Because $P_0$ is data-independent,
\begin{equation*}
\mathbb E_{A',B',W'}f(A',B',W')
=\sum_{j=1}^{L}P_{0j}\,
\mathbb E_{A',B',W'}e^{\lambda[C(K_j)-\hat C'(K_j)]}.
\end{equation*}
Hence, for each fixed $\lambda>0$, with probability at least $1-\delta$, \eqref{eq:thm-1} is bounded by
\begin{equation}
\label{eq:thm-2}
G\le\frac1\lambda\Bigg\{KL(P\Vert P_0)
+\ln\!\Bigg(\frac1\delta\sum_{j=1}^{L}P_{0j}
\mathbb E_{A',B',W'}e^{\lambda[C(K_j)-\hat C'(K_j)]}\Bigg)\Bigg\}.
\end{equation}
We will prove below that, for any $\lambda\in\Gamma$,
\begin{equation}\label{eq: MGF Bcost}
\mathbb E_{A',B',W'}e^{\lambda[C(K)-\hat C'(K)]}
\le e^{\lambda^2 B_{\mathrm{cost}}^2/(8n)}.
\end{equation}
Consequently, \eqref{eq:thm-2} implies
\begin{align*}
G&\le\frac1\lambda\left\{KL(P\Vert P_0)
+\ln\!\left(\frac1\delta\sum_{j=1}^{L}P_{0j}
 e^{\lambda^2B_{\mathrm{cost}}^2/(8n)}\right)\right\}\notag\\
&=\frac{\lambda B_{\mathrm{cost}}^2}{8n}
+\frac{KL(P\Vert P_0)+\ln(1/\delta)}\lambda.
\end{align*}
Because $\Gamma$ is finite and fixed independently of the data, applying a union bound with $\delta/\operatorname{card}(\Gamma)$ gives, simultaneously for all $P$ and all $\lambda\in\Gamma$,
\begin{align*}\label{eq:thm-4}
G\le\frac{\lambda B_{\mathrm{cost}}^2}{8n}
+\frac{KL(P\Vert P_0)+\ln\frac{\operatorname{card}(\Gamma)}\delta}{\lambda}.
\end{align*}
Thus, it remains to prove~\eqref{eq: MGF Bcost}.
We use $s_{ij}(K)$, $\tau_i(K)$, and $B_{\mathrm{cost}}$
as defined in~\eqref{eq:cost-sij},
\eqref{eq:trace-tau}, and~\eqref{eq:Bcost}.

For $t=0,\dots,T-1$, define $M_t:=A(t)+B(t)K(t)$, so that
$x(t+1)=M_tx(t)+w(t)$.
Hence, it is enough to consider the time-varying case.
For a fixed realization of $(A,B,W)$, the quadratic cost is
\[
C_q(K,X_K)=\sum_{t=0}^{T-1}x(t)^\top Z_tx(t)+x(T)^\top Qx(T),
\]
where $Z_t$ is defined in the theorem.
We first expand $x(t)$ in terms of the noise variables.
From $x(t+1)=M_tx(t)+w(t)$ and $x(0)=0$, we obtain
\[
x(t)=\sum_{k=0}^{t-1}(M_{t-1}\cdots M_{k+1})w(k),\quad t=1,\dots,T,
\]
where an empty product is the identity.
Substituting this into the cost expression and grouping terms by the noise indices yields
\[
C_q(K,X_K)=\sum_{t=1}^{T}\sum_{i,j=0}^{t-1}w(i)^\top D_{t,ij}w(j),
\]
where
\[
D_{t,ij}:=(M_{t-1}\cdots M_{i+1})^\top Z_t(M_{t-1}\cdots M_{j+1}).
\]
By grouping terms over time, we define
\[
H_i:=\sum_{t=i+1}^{T}D_{t,ii},\qquad
H_{ij}:=\sum_{t=j+1}^{T}D_{t,ij},\quad i<j,
\]
and rewrite the cost as
\begin{equation*}
C_q(K,X_K)
=\sum_{i=0}^{T-1}w(i)^\top H_iw(i)
+2\sum_{0\le i<j\le T-1}w(i)^\top H_{ij}w(j).
\end{equation*}
The matrices $H_i$ are symmetric and positive semidefinite.
Moreover, by submultiplicativity and the triangle inequality,
\begin{align}
\|H_i\|&\le\rho_Z(K)s_{ii}(K),\label{eq:H-diag-corrected}\\
\|H_{ij}\|_F&\le\rho_Z(K)s_{ij}(K),\quad i<j.\label{eq:H-cross-corrected}
\end{align}
In addition, the entry-wise bounds imply
$\|M_t\|_F\le\rho_A+\rho_B\|K(t)\|\le\rho_M(K)$.
As shown in Appendix~\ref{app:proof-1},
\begin{equation}\label{eq:trace-H-improved}
\operatorname{tr}(H_i)\le\tau_i(K).
\end{equation}

We first consider the diagonal terms.
For each $i$, let $H_i=U_i\Lambda_iU_i^\top$, where
$\Lambda_i=\operatorname{diag}(\mu_1,\ldots,\mu_{d_x})$
and $\mu_j\ge0$. Define $\tilde w(i):=U_i^\top w(i)$.
Each $\tilde w_j(i)$ is $\sigma_w^2$-sub-Gaussian,
but the rotated coordinates need not be independent.
Applying the scalar squared sub-Gaussian MGF bound
and H\"older's inequality to the eigenvalue-weighted terms
(see Appendix~\ref{app:proof-1}) gives
\begin{equation*}\label{eq:proof-1}
\mathbb E_W e^{s(\mathbb E_W[w(i)^\top H_iw(i)]
-w(i)^\top H_iw(i))}
\le\exp\!\left(16s^2\sigma_w^4
[\operatorname{tr}(H_i)]^2\right),
\end{equation*}
for $0\le s\le[4\sigma_w^2\operatorname{tr}(H_i)]^{-1}$.
If $H_i=0$, the inequality is trivial with no restriction on $s$.
Because the disturbances are independent across time,
\begin{align}\label{eq:MGF-diagonal-sum}
&\mathbb E_W\exp\!\left(s\sum_{i=0}^{T-1}
\big(\mathbb E_W[w(i)^\top H_iw(i)]
-w(i)^\top H_iw(i)\big)\right)\notag\\
&\quad\le\exp\!\left(16s^2\sigma_w^4
\sum_{i=0}^{T-1}[\operatorname{tr}(H_i)]^2\right),
\end{align}
provided $0\le s\le
[4\sigma_w^2\max_i\operatorname{tr}(H_i)]^{-1}$,
with the usual convention when all $H_i=0$.

We next consider all cross terms together, without assuming that the individual cross terms are independent.
For notational convenience, set $H_{ji}:=H_{ij}^\top$ when $i<j$.
Independently assign each time index to a random subset $\mathcal I\subseteq\{0,\dots,T-1\}$ with probability $1/2$.
Because each unordered pair is separated by the partition with probability $1/2$,
\[
-2\sum_{i<j}w(i)^\top H_{ij}w(j)
=\mathbb E_{\mathcal I}\left[-4\sum_{i\in\mathcal I,\,j\notin\mathcal I}w(i)^\top H_{ij}w(j)\right].
\]
Here $\mathbb E_{\mathcal I}$ averages only over the random partition, while $w(i)$ is held fixed.
Jensen's inequality therefore gives
\begin{align*}
&\mathbb E_W\exp\left(-2s\sum_{i<j}w(i)^\top H_{ij}w(j)\right)\\
&\quad\le\mathbb E_{\mathcal I}\mathbb E_W\exp\left(-4s\sum_{i\in\mathcal I,\,j\notin\mathcal I}w(i)^\top H_{ij}w(j)\right).
\end{align*}
For a fixed partition, stack the disturbances indexed by $\mathcal I$ and $\mathcal I^c$ into $W_{\mathcal I}$ and $W_{\mathcal I^c}$, and let $H_{\mathcal I,\mathcal I^c}$ be the block matrix with blocks $H_{ij}$, $i\in\mathcal I$, $j\notin\mathcal I$.
The two stacked vectors are independent and have independent scalar coordinates.
Conditioning on $W_{\mathcal I}$ and using sub-Gaussianity,
\begin{equation*}
\mathbb E_{W_{\mathcal I^c}}e^{-4sW_{\mathcal I}^\top H_{\mathcal I,\mathcal I^c}W_{\mathcal I^c}}
\le\exp\left(8s^2\sigma_w^2\|H_{\mathcal I,\mathcal I^c}^\top W_{\mathcal I}\|^2\right).
\end{equation*}
Introducing an independent standard Gaussian vector $g$ only inside the following expectation, we use
$e^{a\|v\|^2}=\mathbb E_g e^{\sqrt{2a}\,g^\top v}$ for $a\ge0$ to obtain
\begin{align*}
&\mathbb E_{W_{\mathcal I}}\exp\left(8s^2\sigma_w^2\|H_{\mathcal I,\mathcal I^c}^\top W_{\mathcal I}\|^2\right)\le\mathbb E_g\exp\left(8s^2\sigma_w^4\|H_{\mathcal I,\mathcal I^c}g\|^2\right)\\
&\quad=\det\!\left(I-16s^2\sigma_w^4H_{\mathcal I,\mathcal I^c}^\top H_{\mathcal I,\mathcal I^c}\right)^{-1/2}\le\exp\left(16s^2\sigma_w^4\|H_{\mathcal I,\mathcal I^c}\|_F^2\right),
\end{align*}
where the last bound holds when
$16s^2\sigma_w^4\|H_{\mathcal I,\mathcal I^c}\|^2\le1/2$.
Since $\|H_{\mathcal I,\mathcal I^c}\|_F^2\le\sum_{i<j}\|H_{ij}\|_F^2$, we conclude
\begin{align}\label{eq:proof-2}
&\mathbb E_W\exp\left(-2s\sum_{0\le i<j\le T-1}w(i)^\top H_{ij}w(j)\right)\notag\\
&\quad\le\exp\left(16s^2\sigma_w^4\sum_{0\le i<j\le T-1}\|H_{ij}\|_F^2\right),
\end{align}
provided $0\le s\le1/(4\sqrt2\,\sigma_w^2\sup_{\mathcal I}\|H_{\mathcal I,\mathcal I^c}\|)$. Further details of the derivation are provided in Appendix~II.

To bound the admissible range uniformly, observe that
$H_{\mathcal I,\mathcal I^c}$ contains at most one block
from each unordered pair $(i,j)$ with $i<j$. Therefore,
\begin{equation*}
\|H_{\mathcal I,\mathcal I^c}\|^2
\le\|H_{\mathcal I,\mathcal I^c}\|_F^2
\le\sum_{i<j}\|H_{ij}\|_F^2
\le\rho_Z(K)^2\sum_{i<j}s_{ij}(K)^2.
\end{equation*}
Thus, \eqref{eq:proof-2} holds whenever
\[
0\le s\le\frac{1}{4\sqrt2\,\sigma_w^2\rho_Z(K)
\sqrt{\sum_{i<j}s_{ij}(K)^2}},
\]
with no cross-term restriction when the sum is zero.

The diagonal and cross terms need not be independent.
Applying Cauchy--Schwarz to their exponentials, using
\eqref{eq:MGF-diagonal-sum} and \eqref{eq:proof-2} at $2s$,
gives
\begin{align}\label{eq:MGF-conditional-small}
&\mathbb E_W e^{s[J(K;A,B)-C_q(K,X_K)]}\notag\\
&\quad\le\exp\Bigg\{32s^2\sigma_w^4
\Bigg[\sum_{i=0}^{T-1}[\operatorname{tr}(H_i)]^2+\sum_{0\le i<j\le T-1}
\|H_{ij}\|_F^2\Bigg]\Bigg\},
\end{align}
provided
\[
0\le s\le\frac{1}{8\sigma_w^2
\max\!\left\{\max_i\tau_i(K),\,
\sqrt2\rho_Z(K)\sqrt{\sum_{i<j}s_{ij}(K)^2}\right\}},
\]
where $J(K;A,B)=\mathbb E_W[C_q(K,X_K)\mid A,B]$.
By~\eqref{eq:trace-H-improved} and
\eqref{eq:H-cross-corrected}, the exponent is bounded by
\begin{align*}
32s^2\sigma_w^4\Bigg[
\sum_i\tau_i(K)^2
+\rho_Z(K)^2\sum_{i<j}s_{ij}(K)^2\Bigg].
\end{align*}
Since the disturbance coordinates are centered and independent,
$\operatorname{Cov}(w(i))\preceq\sigma_w^2I$.
Thus, $J(K;A,B)=\sum_i\mathbb E_W[w(i)^\top H_iw(i)]$
satisfies
\begin{equation}\label{eq:J-bound-grouped}
0\le J(K;A,B)\le\sigma_w^2\sum_{i=0}^{T-1}\tau_i(K).
\end{equation}
The estimate in~\eqref{eq:MGF-conditional-small} is used
only in the restricted range stated above. This is sufficient
because $s=\lambda/n$ and the definition~\eqref{eq: gamma}
ensures the range condition for every $\lambda\in\Gamma$.
The constant above is deterministic and does not depend on
the realized system matrices.

It remains to account for the randomness of $A,B$.
By~\eqref{eq:J-bound-grouped}, the random variable $J(K;A,B)$ lies in a deterministic interval of length at most
$\sigma_w^2\sum_i\tau_i(K)$.
Since $C(K)=\mathbb E_{A,B}J(K;A,B)$, Hoeffding's lemma yields
\begin{equation*}
\mathbb E_{A,B}e^{s[C(K)-J(K;A,B)]}\le\exp\left(\frac{s^2\sigma_w^4}{8}
\Bigg(\sum_i\tau_i(K)\Bigg)^2\right).
\end{equation*}
Conditioning on $(A,B)$ and applying~\eqref{eq:MGF-conditional-small} gives
\begin{align*}
&\mathbb E_{A,B,W}e^{s[C(K)-C_q(K,X_K)]}
\le\exp\left(\frac{s^2 B_{\mathrm{cost}}^2}{8}\right),\\
&0\le s\le\frac{1}{8\sigma_w^2
\max\!\left\{\max_i\tau_i(K),\,
\sqrt2\rho_Z(K)\sqrt{\sum_{i<j}s_{ij}(K)^2}\right\}}.
\end{align*}
Here $B_{\mathrm{cost}}$ is defined by~\eqref{eq:Bcost}.
Finally, the $n$ trajectories generated under each fixed controller
are independent. For $\lambda\in\Gamma$, set $s=\lambda/n$.
The admissible range above is satisfied by construction, and
\begin{equation*}
\mathbb E_{A,B,W}e^{\lambda[C(K)-\hat C(K)]}=\prod_{i=1}^n\mathbb E_{A,B,W}
 e^{\frac\lambda n[C(K)-C_q(K,X_K^{(i)})]}\le\exp\left(\frac{\lambda^2 B_{\mathrm{cost}}^2}{8n}\right).
\end{equation*}
Thus, \eqref{eq: MGF Bcost} holds, completing the proof.
\end{proof}

\subsection{An algorithm for learning controllers}
\label{sec:algorithm-finite}

This subsection addresses Objective 2 by developing
a learning algorithm based on
Theorem~\ref{theorem: PAC-Bayes Bound for Controllers}.
For a fixed $\lambda\in\Gamma$, minimizing the
right-hand side of
\eqref{eq: PAC-Bayes Bound for Finite Controllers}
with respect to $P$ is a convex optimization problem.
Its closed-form solution is the Gibbs posterior
~\cite{c1,c3}:
\begin{equation}\label{eq:finite-gibbs-posterior}
P_\lambda(K_j)
=
\frac{
P_0(K_j)\exp[-\lambda\hat C(K_j)]
}{
\sum_{k=1}^{L}
P_0(K_k)\exp[-\lambda\hat C(K_k)]
}.
\end{equation}

We select $\lambda^\star$ by minimizing the
PAC--Bayes upper bound over $\Gamma$:
\begin{equation}\label{eq:finite-optimal-lambda}
\lambda^\star\in\arg\min_{\lambda\in\Gamma}
\Bigg\{
\tilde C(P_\lambda)
+\frac{\lambda B_{\mathrm{cost}}^2}{8n}
+\frac{KL(P_\lambda\Vert P_0)
+\ln\frac{\operatorname{card}(\Gamma)}{\delta}}
{\lambda}
\Bigg\}.
\end{equation}
Here, $\lambda$ acts as a regularization parameter,
reflecting a trade-off between the tightness of
the PAC--Bayes bound and control performance.
The learned posterior is
$P^\star=P_{\lambda^\star}$.

The complete learning procedure is summarized in
Algorithm~\ref{alg:PAC-Bayes controller learning for time-invariant linear discrete-time system-finite}.

\begin{algorithm}[t]
\caption{PAC--Bayes learning for finite controller space}
\label{alg:PAC-Bayes controller learning for time-invariant linear discrete-time system-finite}
\begin{algorithmic}[1]
\Require Finite controller space $\mathcal K$;
prior $P_0$; $n$ trajectories per controller;
finite set $\Gamma$; $B_{\mathrm{cost}}$;
$\delta\in(0,1)$.
\For{$j=1,\ldots,L$}
  \State Generate $n$ independent trajectories
  under controller $K_j$.
  \State Compute $\hat C(K_j)$ by
  \eqref{eq: empirical cost}.
\EndFor
\For{$\lambda\in\Gamma$}
  \State Compute $P_\lambda$ by
  \eqref{eq:finite-gibbs-posterior}.
  \State Evaluate the PAC--Bayes upper bound
  in \eqref{eq: PAC-Bayes Bound for Finite Controllers}.
\EndFor
\State Select $\lambda^\star$ by
\eqref{eq:finite-optimal-lambda}.
\State Set $P^\star=P_{\lambda^\star}$.
\Ensure $P^\star$; sample $K\sim P^\star$
for each new system.
\end{algorithmic}
\end{algorithm}

\subsection{Data-dependent prior and adaptive controller space}\label{sec:P0-finite}

In the previous sections, the prior distribution $P_0$ was assumed to be fixed independently of the observed dataset. 
While this assumption guarantees the validity of the classical PAC-Bayes bound, it may lead to conservative complexity terms, especially when the controller space is high-dimensional.
To improve the tightness of the bound while preserving its theoretical validity, we adopt a data-splitting strategy and construct a data-dependent prior~\cite{datadependentprior1,datadependentprior2}.

\textbf{Data Splitting.}
Let the available training data be separated into two
independent subsets: pilot data and posterior-training data.
\begin{equation*}
\mathcal S = \big(\mathcal S_{P_0}, \mathcal S_{P}\big),
\end{equation*}
where $\mathcal S_{P_0}$ is used to construct a prior distribution $P_0(\mathcal S_{P_0})$, and $\mathcal S_{P}$ is used to learn the posterior distribution $P$ and evaluate the empirical cost. 
When computing the PAC--Bayes performance bound, $n$ in Theorem~\ref{theorem: PAC-Bayes Bound for Controllers} is the number of independent evaluation trajectories per controller in $\mathcal S_P$, not the total number of trajectories across all controllers.

Conditional on $\mathcal S_{P_0}$, the prior $P_0(\mathcal S_{P_0})$ is fixed and independent of the data $\mathcal S_{P}$ used for empirical cost evaluation. 
Therefore, Theorem~\ref{theorem: PAC-Bayes Bound for Controllers} remains applicable conditionally on $\mathcal S_{P_0}$, using the per-controller evaluation sample size $n$. Compared with a fixed data-independent prior, this construction allows the prior to concentrate on regions selected using the independent pilot data. 
As a result, the KL divergence term can be significantly reduced, leading to a tighter generalization bound. The effectiveness of this approach is demonstrated in
Subsection~\ref{sec:experiment-finite}.

\textbf{Adaptive construction of $\mathcal K$ and $P_0$.}
Notice that the controller space $\mathcal K$ needs to be 
specified for Algorithm~\ref{alg:PAC-Bayes controller learning for time-invariant linear discrete-time system-finite}.
How to choose a good $\mathcal K$ is a problem by itself.
In this section, we discuss how to adaptively construct 
$\mathcal K$ and $P_0$ jointly using $\mathcal S_{P_0}$.
Beyond specifying a parametric prior centered at a preliminary estimator, we further use the data in $\mathcal S_{P_0}$ to adaptively refine a finite controller set. 
The resulting finite set $\mathcal K^{\mathrm{final}}=\mathcal K(\mathcal S_{P_0})$ is fixed during posterior learning, and the prior $P_0(\mathcal S_{P_0})$ is defined on this same set. The posterior $P$ is then learned on $\mathcal K^{\mathrm{final}}$ from independent evaluation data.

The main idea of Algorithm~\ref{alg:adaptive-prior} is to use independent pilot trajectories, collectively denoted by $\mathcal S_{P_0}$, to iteratively refine the controller space. New trajectories are generated for each candidate controller at each refinement iteration; all pilot data are kept separate from $\mathcal S_P$.At each iteration, we construct a distribution over the
current grid using the empirical costs from the pilot data
(Lines 7--9 of Algorithm~\ref{alg:adaptive-prior}). If the stopping criterion in Algorithm~\ref{alg:adaptive-prior}
is not met, we refine the intervals according to
Algorithm~\ref{alg:adaptive-refinement} and evaluate
the resulting grid in the next iteration. The controller space and distribution from the final evaluated grid are used as $\mathcal K^{\mathrm{final}}$ and the data-dependent prior $P_0(\mathcal S_{P_0})$, respectively. The interval update is detailed in Algorithm~\ref{alg:adaptive-refinement}. For time-varying controllers, the same construction is applied to the entries of each $K(t)$, with the time index included in the grid. The controller with the largest weight under the current distribution is selected as the refinement center (Line 2). Each entry-wise interval is then centered at the corresponding entry of this controller and reduced to half of its current width (Lines 4--6). The refined intervals define the controller space for the next iteration.
\begin{algorithm}[t]
\caption{Adaptive construction of a data-dependent prior $P_0(\mathcal S_{P_0})$ via grid refinement}
\label{alg:adaptive-prior}
\begin{algorithmic}[1]
\State \textbf{Input:} Initial controller intervals $\{[a_{jk}^{(0)},b_{jk}^{(0)}]\}$; grid sizes $\{N_{jk}\}$; tolerance $\varepsilon>0$ (assumed smaller than the initial maximum interval width); pilot sample size $n_0$ per controller; fixed pilot weight parameter $\lambda_0>0$.
\State \textbf{Prior construction:}
\State Set $r\gets0$ and $\mathrm{done}\gets\mathrm{false}$; initialize the pilot dataset $\mathcal S_{P_0}$.
\While{$\mathrm{done}=\mathrm{false}$}
  \State Construct the finite grid $\mathcal K^{(r)}=\{K_1^{(r)},\ldots,K_{L_r}^{(r)}\}$ over the current intervals.
  \For{$\ell=1,\ldots,L_r$}
    \State Generate $n_0$ independent pilot trajectories under $K_\ell^{(r)}$ and add them to $\mathcal S_{P_0}$.
    \State Compute $\hat C_0^{(r)}(K_\ell^{(r)})$, the average quadratic cost of these $n_0$ pilot trajectories.
  \EndFor
  \State Set $P_{\mathrm{ref}}^{(r)}:=\mathrm{Uniform}(\mathcal K^{(r)})$.
  \State Construct the prior-learning weights
  \State $\displaystyle P^{(r)}(K_\ell^{(r)})\propto P_{\mathrm{ref}}^{(r)}(K_\ell^{(r)})\exp[-\lambda_0\hat C_0^{(r)}(K_\ell^{(r)})]$, normalized over $\ell=1,\ldots,L_r$.
  \If{$\max_{j,k}(b_{jk}^{(r)}-a_{jk}^{(r)})\le\varepsilon$}
    \State Set $\mathrm{done}\gets\mathrm{true}$.
  \Else
    \State Refine the intervals using Algorithm~\ref{alg:adaptive-refinement}.
    \State Set $r\gets r+1$.
  \EndIf
\EndWhile
\State Set $\mathcal K^{\mathrm{final}}:=\mathcal K^{(r)}$ and $P_0(\mathcal S_{P_0}):=P^{(r)}$.
\State \textbf{Output:} $\mathcal K^{\mathrm{final}}$ and the data-dependent prior $P_0(\mathcal S_{P_0})$ on this same grid.
\end{algorithmic}
\end{algorithm}
\begin{algorithm}[t]
\caption{Subroutine for adaptive controller-space refinement}
\label{alg:adaptive-refinement}
\begin{algorithmic}[1]
\State \textbf{Input:} prior-learning distribution $P^{(r)}$ over $\mathcal K^{(r)}$; current intervals $\{[a_{jk}^{(r)},b_{jk}^{(r)}]\}$
\State Select a representative controller:
\begin{equation*}
K_{\max}^{(r)}
\in
\arg\max_{K\in\mathcal K^{(r)}} P^{(r)}(K)
\end{equation*}
\For{$j=1,\ldots,d_u$ and $k=1,\ldots,d_x$}
    \State Compute the current interval width:
    \begin{equation*}
    \Delta_{jk}^{(r)}
    \gets
    b_{jk}^{(r)}-a_{jk}^{(r)}
    \end{equation*}
    \State Set the refinement center:
    \begin{equation*}
    c_{jk}^{(r)}
    \gets
    \big[K_{\max}^{(r)}\big]_{jk}
    \end{equation*}
    \State Refine the interval around $c_{jk}^{(r)}$:
    \begin{equation*}
    a_{jk}^{(r+1)}
    \gets
    c_{jk}^{(r)}
    -\frac{1}{4}\Delta_{jk}^{(r)},\quad
    b_{jk}^{(r+1)}
    \gets
    c_{jk}^{(r)}
    +\frac{1}{4}\Delta_{jk}^{(r)}
    \end{equation*}
\EndFor
\State \textbf{Output:} refined intervals $\{[a_{jk}^{(r+1)},b_{jk}^{(r+1)}]\}$
\end{algorithmic}
\end{algorithm}

Compared with a fixed uniform discretization over a large search region, this adaptive refinement allocates computational effort to regions that are more consistent with the observed data. 
Consequently, it reduces unnecessary exploration of unlikely controllers and improves the efficiency of prior construction.
\begin{remark}[Alternative controller-space refinement]
In Algorithm~\ref{alg:adaptive-prior}, we use a particular 
subroutine to update the controller space. 
We note that other adaptive refinement strategies can also 
be used, and exploring this possibility could be a future 
research direction. For example, when the prior data are 
limited, the controllers may be ranked by probability, 
and the smallest set containing at least $75\%$ of the 
total probability mass can be retained to update the 
entry-wise controller intervals.
\end{remark}

\subsection{Numerical Experiments}\label{sec:experiment-finite}

\textbf{Example 1} (Learning effectiveness for an unstable
system: Comparison with LQG)
We compare the time-invariant controller learned by the
proposed data-dependent-prior method with the finite-horizon
LQG controller for a fixed but unknown unstable linear
time-invariant system.
We set
$d_x=d_u=4$, $x(0)=0$, $Q=I_4$, and $R=0.1I_4$.
The entries of $A$ and $B$ are sampled independently
and uniformly from $[0.4,0.5]$.
The resulting system is open-loop unstable, satisfying
$r_A\approx1.759>1$.
The matrices $A$ and $B$ are sampled once and remain
fixed across all trajectories and time horizons.
The process noise is Gaussian with independent coordinates
whose standard deviations are generated as
$\sigma_i=0.5(0.45+0.6\xi_i)$,
where $\xi_i\sim\mathcal U[0,1]$ for $i=1,\ldots,d_x$.
We use $\sigma_w=\max_i\sigma_i\approx0.4171$ as the
theoretical sub-Gaussian parameter.
We consider
$T\in\{20,40,60,80,100\}$.
The initial interval for each entry of $K$ is $[-1,1]$.
At each prior-refinement iteration, a finite set of
$L=201$ controllers is constructed, consisting of the box
center and 200 space-filling candidates.
We generate $n_0=1$ independent pilot trajectory for each
controller, and the prior-learning distribution is
computed using $\lambda_0=0.1$.
Following Algorithm~3, the controller with the largest
prior-learning weight is selected as the refinement center,
and each controller interval is reduced to half of its
previous width, with refinement tolerance $\varepsilon=0.2$.
This results in five prior-learning iterations for each
time horizon.
For posterior learning, $n=50$ fresh trajectories per
controller are generated, and the posterior is obtained
by minimizing the PAC--Bayes upper bound in Theorem~1.
We set $\delta=0.025$ and use a finite candidate set
$\Omega$ containing 1601 preselected values of $\lambda$,
logarithmically spaced from $e^{-3000}$ to $e^6$,
with the admissible set $\Gamma$ determined by Theorem~1.
The posterior-expected true cost is estimated using
1000 independent test trajectories per controller.
For comparison, the finite-horizon LQG controller is
computed from the true system matrices using the
Riccati recursion, and its expected cost is estimated
using 1000 independent test trajectories.

\begin{figure}[htbp]
  \centering
  \includegraphics[width=\columnwidth]{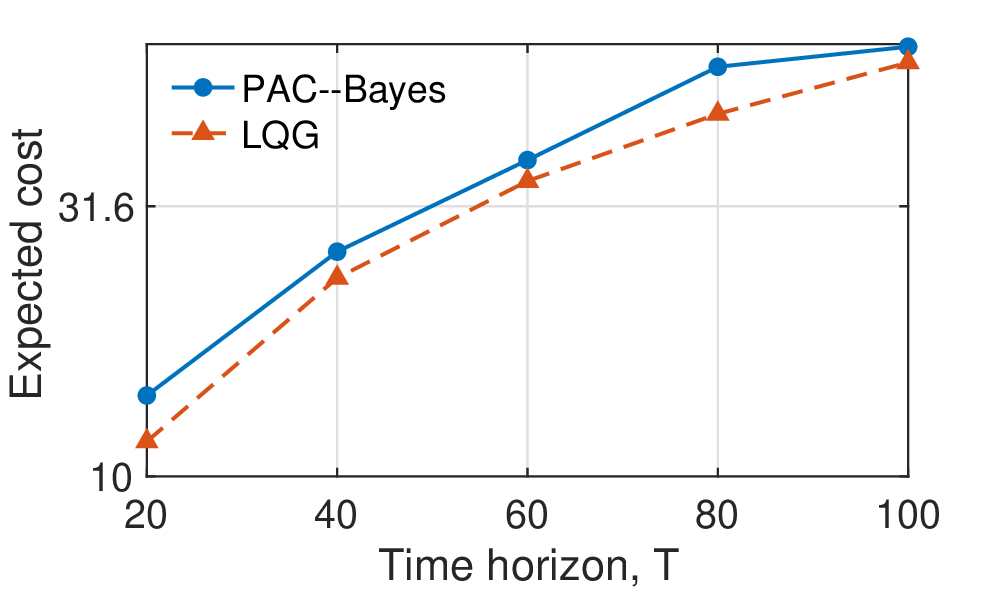}
  \caption{\footnotesize
  Comparison of the proposed PAC--Bayes method and
  finite-horizon LQG for a fixed open-loop unstable
  system. The PAC--Bayes controller is learned from
  trajectory data without knowing $A$ and $B$, whereas
  LQG uses the true system matrices.
  }
  \label{fig:ex2}
\end{figure}

As shown in Fig.~\ref{fig:ex2}, the proposed PAC--Bayes
method achieves expected costs reasonably close to those
of finite-horizon LQG across different time horizons,
despite having no access to the true system matrices.
The expected costs of both methods increase with the
time horizon, while the performance gap remains moderate.
In this example, the learned posterior remains close to
the data-dependent prior due to the small values of
$\lambda^\star$.
These results demonstrate the effectiveness of the
proposed learning method, particularly the adaptive
prior refinement, for a fixed open-loop unstable system.

\textbf{Example 2} (Data-dependent prior)
We now investigate the effect of adaptive prior refinement
on the expected cost and the PAC--Bayes bound.
We set $T=20$, $x(0)=0\in\mathbb{R}^2$, $Q=I_2$, and
$R=0.1$, and consider $K\in\mathbb{R}^{1\times2}$.
The entries of $A$ and $B$ follow truncated Gaussian distributions
supported on $[0.01,0.06]$ and $[0.30,0.40]$, respectively.
Their means are sampled uniformly from their respective support
intervals, and their standard deviations are sampled uniformly
from $[0,0.1]$.
The process noise is Gaussian with standard deviation $0.5$,
and the theoretical sub-Gaussian parameter is $\sigma_w=0.5$.
The initial interval for each entry of $K$ is $[-1,1]$.
At each prior-refinement iteration, a $3\times3$ Cartesian grid
of $L=9$ controllers is constructed over the current controller
box, including its center, and $n_0=1$ independent pilot
trajectory is generated for each controller.
The prior-learning distribution is computed using
$\lambda_0=0.1$ and a uniform reference distribution.
Following Algorithm~3, the controller with the largest
prior-learning weight is selected as the refinement center,
and each controller interval is reduced to half of its
previous width, with refinement tolerance $\varepsilon=0.12$.
Thus, prior iteration $r$ uses $9r$ pilot trajectories
in total. For $r\geq2$, the iteration starts from the
controller box obtained at iteration $r-1$.
We compare prior iterations
$r\in\{1,3,5\}$,
and use
$n\in\{50,100,200,500,1000\}$
fresh posterior-training trajectories per controller.
We set $\delta=0.05$.
The candidate set
$\Omega\subset[10^{-4},10]$ contains 75 logarithmically
spaced values.
For each setting, the admissible set $\Gamma$ is determined
by Theorem~1, and $\lambda^\star$ is selected by minimizing
the PAC--Bayes upper bound as in Algorithm~1.
The posterior-expected true cost is estimated using
1000 independent test trajectories per controller.

\begin{figure}[htbp]
  \centering
  \includegraphics[width=0.5\textwidth]{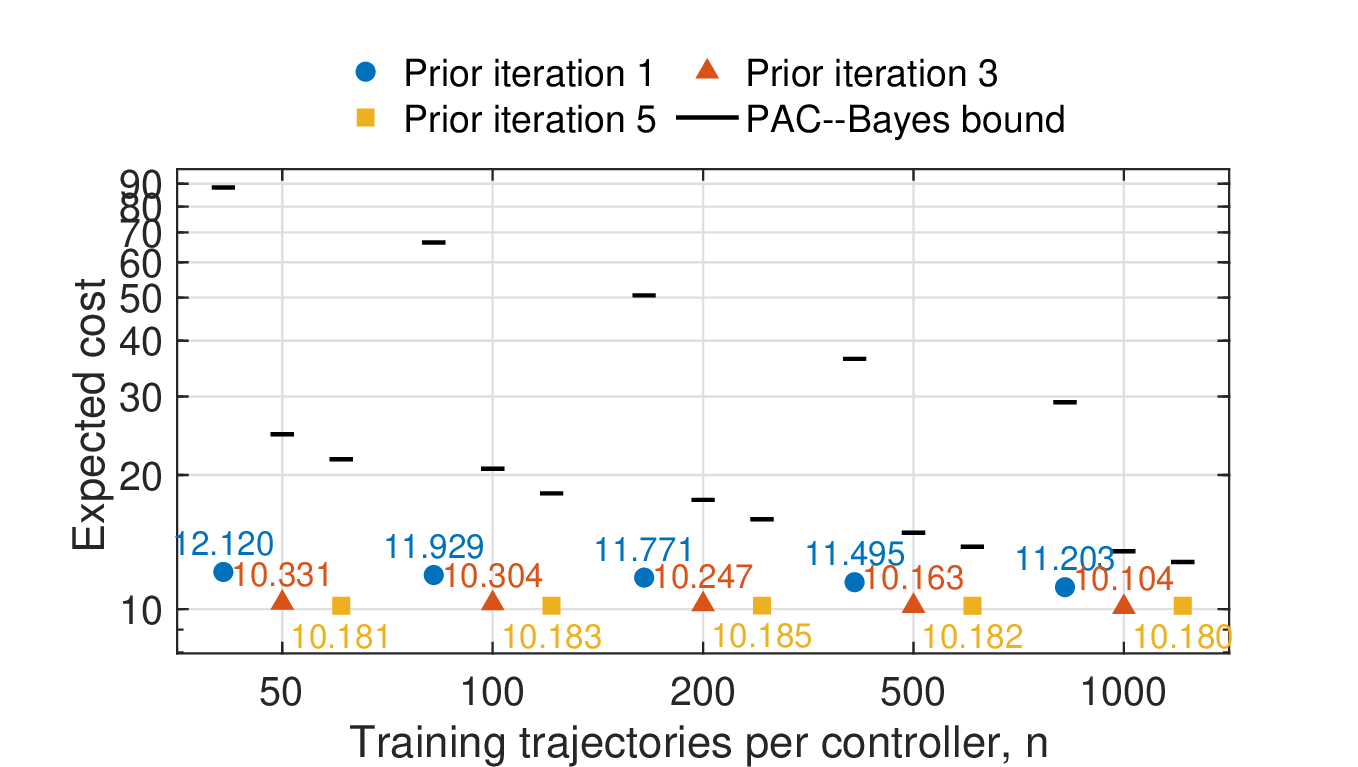}
  \caption{\footnotesize
  Effect of sequential data-dependent-prior refinement.
  The coloured markers show the posterior-expected true costs
  for prior iterations $r\in\{1,3,5\}$, and the black horizontal
  segments show the corresponding theoretical PAC--Bayes
  upper bounds.
  The horizontal axis gives the number of posterior-training
  trajectories per controller.
  }
  \label{fig:ex1}
\end{figure}

As shown in Fig.~\ref{fig:ex1}, the theoretical PAC--Bayes
bounds remain above the corresponding posterior-expected true
costs for all tested settings.
Increasing the number of prior-refinement iterations
substantially reduces the theoretical bound.
The expected cost also decreases after the initial
refinement, while the difference between later iterations
is relatively small.
For a fixed prior iteration, increasing the posterior-training
sample size further tightens the bound, while the expected
cost changes slightly.

\section{Infinite controller space}
\label{sec:infinite}
We consider the infinite controller space
$\mathcal K=\prod_{t=0}^{T-1}\mathcal K_t$
from Section~\ref{sec:problem-formulaiton}.
Unlike the finite case, where $P$ can be represented by a probability
mass function, $P$ is now a general probability measure on $\mathcal K$.
For tractability, we restrict $P$ to a structured family, such as
truncated Gaussian distributions, and learn it as described in
Subsection~\ref{sec:algorithm-infinite}.

\subsection{PAC-Bayes bound for an infinite controller space}
Unlike the finite controller case, the Gibbs empirical cost over an
infinite controller space involves an integral over $P$ that cannot
be evaluated directly from finitely many observed trajectories.
Our objective is to minimize the PAC--Bayes upper bound to learn $P$.
We therefore approximate the Gibbs empirical cost by Monte Carlo
sampling and use an MGF bound to control the approximation error.
Each sampled controller is evaluated using its own independent
trajectories; the system matrices and disturbances are not observed.

\begin{theorem}[PAC-Bayes bound for infinite controller space]
\label{thm:pb-mc-hoeffding}
Consider the system~\eqref{eq:x-Ax-Bu-w}--\eqref{eq:u-kx}
under Assumptions~\ref{assumption}, with the additional disturbance
conditions stated in
Theorem~\ref{theorem: PAC-Bayes Bound for Controllers}.
Let $\mathcal K\subseteq\mathbb R^{d_u\times d_x}$ be an infinite
time-invariant controller space. For the time-varying case, let
$\mathcal K=\prod_{t=0}^{T-1}\mathcal K_t$, where each $\mathcal K_t$
is an infinite controller space at time $t$.
Let $P_0$ be any prior independent of the current evaluation data (possibly constructed from independent pilot data), and assume
$\|K(t)\|\le B_K$ for every $K\in\mathcal K$ and
$t=0,\ldots,T-1$. Define
\begin{align}
\rho_Z^{\max}&:=\|Q\|_F+B_K^2\|R\|_F,\notag\\
H&:=8\sigma_w^2Td_x\rho_Z^{\max}
\left(\sum_{\ell=0}^{T-1}(\rho_A+\rho_BB_K)^\ell\right)^2.
\label{eq:H-infinite}
\end{align}
We consider the nontrivial case $H>0$. Define $\Gamma$ and $B_{\mathrm{cost}}$ as in
\eqref{eq: gamma} and \eqref{eq:Bcost}, respectively,
with $\mathcal K$ being the infinite controller space
defined in this theorem.
Assume that $\Gamma$
is nonempty and fixed independently of the evaluation data.

Let $P$ be any distribution satisfying $P\ll P_0$.
The distribution $P$ may depend on previously observed data.
After fixing $P$, draw
$K_1,\ldots,K_{L'}\overset{\mathrm{i.i.d.}}{\sim}P$,
independently of the system parameters and disturbances.
Generate $n$ independent trajectories for each $K_j$,
using fresh realizations independent of the previously
observed data and across both $j$ and $i$.
Define
\begin{equation}\label{eq: tilde CLprime}
\tilde C_{L'}(P):=\frac1{L'}\sum_{j=1}^{L'}\hat C(K_j),
\end{equation}
where $\hat C(K_j)$ is given by~\eqref{eq: empirical cost}.
Then, for any $\delta,\delta'\in(0,1)$ with
$\delta+\delta'<1$, with probability at least
$1-\delta-\delta'$ over the current evaluation samples,
simultaneously for all $\lambda\in\Gamma$,
\begin{align}\label{eq:thm2-mc}
\bar C(P)\le{}&\tilde C_{L'}(P)
+4H\sqrt{\frac{2}{L'}\ln\frac1{\delta'}}
+\frac{2H}{L'}\ln\frac1{\delta'}\notag\\
&+\frac{\lambda B_{\mathrm{cost}}^2}{8nL'}
+\frac{KL(P\Vert P_0)
+\ln\frac{\operatorname{card}(\Gamma)}{\delta}}{\lambda}.
\end{align}
\end{theorem}
Unlike Theorem~\ref{theorem: PAC-Bayes Bound for Controllers},
Theorem~\ref{thm:pb-mc-hoeffding} requires the distribution
$P$ to be fixed before generating the new samples.
\begin{remark}[Time-invariant dynamics as a special case]
The result covers time-invariant dynamics by taking
$A(0)=\cdots=A(T-1)=A$ and $B(0)=\cdots=B(T-1)=B$
almost surely.
\end{remark}

\begin{proof}[Proof of Theorem~\ref{thm:pb-mc-hoeffding}]
The main difficulty is that the Gibbs empirical cost
cannot be directly computed over an infinite controller
space. We use it as an intermediate quantity to connect
the Gibbs expected cost with its Monte Carlo approximation.
The PAC--Bayes analysis controls the generalization gap,
while a sub-gamma MGF bound controls the Monte Carlo
approximation error. Combining these two results yields
a computable upper bound on the Gibbs expected cost. We first establish a uniform exponential moment bound
for the quadratic trajectory cost.

For any $K\in\mathcal K$, the closed-loop matrices satisfy
$\|A(t)+B(t)K(t)\|\le\rho_A+\rho_BB_K$.
Since $x(0)=0$,
\begin{align*}
\|x(t)\|&\le\sum_{s=0}^{t-1}
(\rho_A+\rho_BB_K)^{t-1-s}\|w(s)\|.
\end{align*}
The Cauchy--Schwarz inequality and the convolution bound imply
\begin{equation*}\label{eq:infinite-state-sum}
\sum_{t=1}^{T}\|x(t)\|^2
\le{}\left(\sum_{\ell=0}^{T-1}
(\rho_A+\rho_BB_K)^\ell\right)^2\times\sum_{s=0}^{T-1}\|w(s)\|^2.
\end{equation*}
Consequently,
\begin{equation*}\label{eq:infinite-cost-pathwise}
0\le C_q(K,X_K)\le
\frac{H}{8\sigma_w^2Td_x}
\sum_{s=0}^{T-1}\|w(s)\|^2.
\end{equation*}
For a centered $\sigma_w^2$-sub-Gaussian scalar disturbance,
the tail bound gives
\begin{equation*}
\mathbb E\exp\!\left(\frac{w_k(s)^2}{8\sigma_w^2}\right)
\le 1+\frac1{4\sigma_w^2}
\int_0^\infty e^{-3u/(8\sigma_w^2)}\,\mathrm du=\frac53.
\end{equation*}
Applying H\"older's inequality to the $Td_x$ noise
coordinates yields
\begin{equation*}\label{eq:infinite-cost-exp}
\sup_{K\in\mathcal K}\mathbb E
\exp\!\left(\frac{C_q(K,X_K)}{H}\right)
\le\frac53\le2.
\end{equation*}
This estimate is uniform over the admissible system matrices.

For the proof, let $\xi_j^{(i)}$ denote the independently drawn
system parameters and disturbances used by trajectory $(j,i)$.
For every $K\in\mathcal K$, let $X_{K,j}^{(i)}$
denote the trajectory generated under controller
$K$ using $\xi_j^{(i)}$.
Define
\begin{align*}
\hat C_j(K)&:=\frac1n\sum_{i=1}^n
C_q(K,X_{K,j}^{(i)}),\quad
\hat C(K):=\frac1{L'}\sum_{j=1}^{L'}\hat C_j(K),\\
\tilde C(P)&:=\int_{\mathcal K}\hat C(K)\,\mathrm dP(K).
\end{align*}
Only the trajectories under the sampled controllers
$K_j$ are observed. The remaining trajectories
are introduced only for theoretical analysis,
using the same realizations $\xi_j^{(i)}$
for all $K\in\mathcal K$.

For any fixed $K\in\mathcal K$, the single-trajectory MGF
established in the proof of
Theorem~\ref{theorem: PAC-Bayes Bound for Controllers},
with the uniform constant in~\eqref{eq:Bcost}, applies to
the $nL'$ independent realizations $\xi_j^{(i)}$. Thus, for every
$\lambda\in\Gamma$,
\begin{equation*}
\mathbb E e^{\lambda[C(K)-\hat C(K)]}
\le e^{\lambda^2B_{\mathrm{cost}}^2/(8nL')}.
\end{equation*}
The original $\Gamma$ is admissible because
$\lambda/(nL')\le\lambda/n$ for $L'\ge1$.
Since $P_0$ is data-independent, integration with respect to
$P_0$, followed by Markov's inequality and a union bound over
$\Gamma$, yields, with probability at least $1-\delta$,
\begin{equation*}
\ln\int_{\mathcal K}
 e^{\lambda[C(K)-\hat C(K)]}\,\mathrm dP_0(K)
\le\frac{\lambda^2B_{\mathrm{cost}}^2}{8nL'}
+\ln\frac{\operatorname{card}(\Gamma)}{\delta},
\quad\forall\lambda\in\Gamma.
\end{equation*}
The change-of-measure inequality therefore gives, on this event,
for all $P\ll P_0$ and all $\lambda\in\Gamma$,
\begin{equation*}\label{eq:infinite-first-layer}
\bar C(P)\le{}\tilde C(P)
+\frac{\lambda B_{\mathrm{cost}}^2}{8nL'}
+\frac{KL(P\Vert P_0)
+\ln\frac{\operatorname{card}(\Gamma)}{\delta}}{\lambda}.
\end{equation*}

Fix $P$ independently of the current evaluation data and define
\begin{equation*}
\Delta_j:=\int_{\mathcal K}\hat C_j(K)\,\mathrm dP(K)
-\hat C_j(K_j).
\end{equation*}
Because $K_j\sim P$ is independent of the underlying
random realizations $\xi_j^{(i)}$, we have
$\mathbb E\Delta_j=0$.
By~\eqref{eq:infinite-cost-exp} and Jensen's inequality,
\begin{equation*}
\mathbb E\exp\!\left(\frac{\int\hat C_j(K)
\,\mathrm dP(K)}{H}\right)\le2,\quad
\mathbb E e^{\hat C_j(K_j)/H}\le2.
\end{equation*}
Both terms are nonnegative; Cauchy--Schwarz gives
\begin{equation*}
\mathbb E e^{|\Delta_j|/(2H)}\le2.
\end{equation*}
Since $\mathbb E\Delta_j=0$, expansion of the exponential
and $\mathbb E|\Delta_j|^r\le2r!(2H)^r$ imply
\begin{equation*}\label{eq:infinite-mc-one-mgf}
\ln\mathbb E e^{s\Delta_j}
\le\frac{8H^2s^2}{1-2Hs},
\qquad 0<s<\frac1{2H}.
\end{equation*}
The independent random variables $\Delta_1,\ldots,\Delta_{L'}$
satisfy
\[
\tilde C(P)-\tilde C_{L'}(P)
=\frac{1}{L'}\sum_{j=1}^{L'}\Delta_j.
\]
Hence,
\begin{equation*}\label{eq:infinite-mc-mgf}
\ln\mathbb E e^{s[\tilde C(P)-\tilde C_{L'}(P)]}
\le\frac{8H^2s^2}{L'(1-2Hs/L')},
\quad 0<s<\frac{L'}{2H}.
\end{equation*}
This is a sub-gamma MGF bound with variance factor
$16H^2/L'$ and scale factor $2H/L'$.
The Chernoff inequality gives
\begin{equation}\label{eq:infinite-mc-tail}
\mathbb P\Bigg(\tilde C(P)\le\tilde C_{L'}(P)
+4H\sqrt{\frac{2}{L'}\ln\frac1{\delta'}}
+\frac{2H}{L'}\ln\frac1{\delta'}\Bigg)
\ge1-\delta'.
\end{equation}
This event is for the fixed $P$; it does not hold
simultaneously for all $P$ learned using the current samples.

The event in~\eqref{eq:infinite-first-layer} has probability
at least $1-\delta$, and the event in~\eqref{eq:infinite-mc-tail}
has probability at least $1-\delta'$. On their intersection,
we obtain~\eqref{eq:thm2-mc}. The union bound gives the
claimed probability $1-\delta-\delta'$.
\end{proof}

\subsection{A learning algorithm for infinite controller spaces}
\label{sec:algorithm-infinite}

Unlike the finite controller space case, where we can
directly optimize the probability mass function of the
posterior distribution, the posterior distribution for
the infinite controller space is usually parameterized,
and its parameters are optimized using iterative algorithms.
One obstacle in our problem setup is that we cannot
directly compute the gradient of the trajectory-dependent
cost. The reason is that the derivatives of the state
trajectory with respect to the controller gains depend
on the unknown system matrices $A(t)$ and $B(t)$.
Therefore, we adopt a zeroth-order optimization method
to learn the parameterized posterior $P_\theta$.
This approach estimates gradient information using
Monte Carlo evaluations of the PAC--Bayes upper bound,
without requiring explicit system identification.

We consider a parameterized distribution $P_\theta$,
such as a truncated Gaussian, with $P_\theta\ll P_0$
throughout learning.
For each objective evaluation, the distribution is fixed
before sampling controllers and trajectories. Each sampled
controller is evaluated using its own $n$ independent
trajectories, and only the observed quadratic costs are used.

For a distribution $P_\theta$ fixed before the current
samples are generated, define the stochastic learning
objective
\begin{align}\label{eq:phi}
\Phi(P_\theta):={}&
\frac{1}{L'}\sum_{j=1}^{L'}\hat C(K_j)
+4H\sqrt{\frac{2}{L'}\ln\frac{1}{\delta'}}+\frac{2H}{L'}\ln\frac{1}{\delta'}\notag\\
&+\min_{\lambda\in\Gamma}\Bigg\{
\frac{\lambda B_{\mathrm{cost}}^2}{8nL'}+
\frac{KL(P_\theta\Vert P_0)
+\ln\frac{\operatorname{card}(\Gamma)}{\delta}}{\lambda}
\Bigg\},
\end{align}
where $K_1,\ldots,K_{L'}\overset{\mathrm{i.i.d.}}{\sim}P_\theta$
and their trajectories are sampled anew for each evaluation.
The Monte Carlo deviation term
$4H\sqrt{\frac{2}{L'}\ln\frac{1}{\delta'}}
+\frac{2H}{L'}\ln\frac{1}{\delta'}$
in~\eqref{eq:phi} is independent of $\theta$;
it is retained for consistency with the theoretical bound.
Different evaluations in the learning stage use independent
controller and trajectory samples.

\begin{algorithm}[t]
\caption{PAC--Bayes learning for infinite controller space}
\label{alg:PAC-Bayes controller learning for time-invariant linear discrete-time system-infinite}
\begin{algorithmic}[1]
\State \textbf{Input:} Initial parameters $\theta_0$;
prior $P_0$; $\delta,\delta'\in(0,1)$ with
$\delta+\delta'<1$; step size $\eta>0$;
smoothing parameter $h>0$; iterations $\mathrm{Iter}$;
number of random directions $m$;
controller samples $L'$; $n$ trajectories per controller;
finite set $\Gamma$; constants $H$ and $B_{\mathrm{cost}}$.

\State Set $\theta\gets\theta_0$.
\For{$k=1,\ldots,\mathrm{Iter}$}
    \State Compute the gradient estimate $\hat G_\theta$
    using Algorithm~\ref{alg:gradient-estimation}.
    \State Update $\theta\gets\theta-\eta\hat G_\theta$
    within the admissible parameter set.
\EndFor

\State \textbf{Independent final evaluation:}
\State Fix $P^\star\gets P_\theta$; do not update it
using the final evaluation samples.
\State Draw $K_j^{\mathrm{eval}}\overset{\mathrm{i.i.d.}}{\sim}
P^\star$, $j=1,\ldots,L'$, and generate $n$
fresh independent trajectories per controller,
independently of all learning-stage data.
\State Compute
$\tilde C_{L'}^{\mathrm{eval}}(P^\star)
:=\frac{1}{L'}\sum_{j=1}^{L'}
\hat C^{\mathrm{eval}}(K_j^{\mathrm{eval}})$.
\State Set $U_{\mathrm{eval}}(P^\star)$ to the minimum
of the right-hand side of \eqref{eq:thm2-mc}
over $\lambda\in\Gamma$, using the fresh
evaluation samples.

\State \textbf{Output:} Final distribution $P^\star$;
a controller $K\sim P^\star$;
certified upper bound $U_{\mathrm{eval}}(P^\star)$.
\end{algorithmic}
\end{algorithm}

\begin{algorithm}[t]
\caption{Subroutine for zeroth-order gradient estimation}
\label{alg:gradient-estimation}
\begin{algorithmic}[1]
\State \textbf{Input:} Current parameters $\theta$;
smoothing parameter $h>0$;
number of random directions $m$;
controller samples $L'$; $n$ trajectories per controller;
prior $P_0$; confidence parameters $\delta,\delta'$;
finite set $\Gamma$; constants $H$ and $B_{\mathrm{cost}}$.

\State Initialize $\hat G_\theta\gets 0$.
\For{$i=1,\ldots,m$}
    \State Sample
    $\Delta_i\sim\mathcal N(0,I_{\dim(\theta)})$.
    \State Set $\theta_i'\gets\theta+h\Delta_i$.
    \State Independently sample $L'$ controllers
    from $P_\theta$ and $P_{\theta_i'}$.
    \State Generate $n$ fresh independent
    trajectories under each sampled controller.
    \State Compute independent evaluations
    $\Phi_i(P_\theta)$ and $\Phi_i(P_{\theta_i'})$
    using~\eqref{eq:phi}.
    \State Update
    \[
    \hat G_\theta\gets\hat G_\theta+
    \frac{\Phi_i(P_{\theta_i'})
    -\Phi_i(P_\theta)}{h}\Delta_i.
    \]
\EndFor
\State Set $\hat G_\theta\gets\frac{1}{m}\hat G_\theta$.
\State \textbf{Output:} Gradient estimate $\hat G_\theta$.
\end{algorithmic}
\end{algorithm}

The complete learning procedure is summarized in
Algorithm~\ref{alg:PAC-Bayes controller learning for time-invariant linear discrete-time system-infinite},
where the gradient estimate is computed using
Algorithm~\ref{alg:gradient-estimation}.
Other gradient estimation methods can also be used
to replace this subroutine.

The gradient updates aim to minimize the Monte Carlo
evaluations of the PAC--Bayes upper bound in~\eqref{eq:phi}.
Since the final evaluation data are independent of the
learning stage, Theorem~\ref{thm:pb-mc-hoeffding} applies
to the learned posterior $P^\star$, providing a performance
guarantee with probability at least $1-\delta-\delta'$.

\subsection{Data-dependent prior and adaptive controller space}\label{sec:P0-infinite}

The data-dependent prior construction in Subsection~\ref{sec:P0-finite} extends directly to the infinite-controller setting. In this case, $P_0(\mathcal S_{P_0})$ is selected from a tractable parametric family, such as truncated Gaussian distributions or mixtures of compact components, using the preliminary dataset $\mathcal S_{P_0}$. The resulting prior is then used in the main learning stage based on $\mathcal S_P$.

\subsection{Numerical Experiment}

\noindent\textbf{Example 3 (Comparison of Finite and Infinite Controller Spaces).}
We compare PAC--Bayes learning over finite and infinite
controller spaces under the same total number of training
trajectories. As discussed in Section~IV, data-dependent
prior learning can help identify a promising controller
region containing well-performing controllers.
Motivated by this, we assume that such a region has
already been identified and compare the two methods
using the same controller interval.

We consider a time-invariant system with
$d_x=2$, $d_u=1$, $T=10$, $x_0=0$,
$Q=Q_T=I_2$, and $R=30$.
The entries of $A$ and $B$ follow truncated Gaussian
distributions supported on $[-0.08,0.20]$ and
$[0.35,0.55]$, respectively, with means
$
\mu_A=
\begin{bmatrix}
0.17 & 0.06\\
0.07 & 0.14
\end{bmatrix},
\quad
\mu_B=
\begin{bmatrix}
0.49\\
0.46
\end{bmatrix},
$
and standard deviations $0.022$ and $0.025$,
respectively.
The system matrices are sampled independently for
each trajectory and remain fixed over the horizon.
The process noise is Gaussian with independent
coordinates and standard deviations $0.22$ and $0.20$.
Both methods use the same controller space
$
\mathcal K=[-0.2539,0.2461]\times[-0.2532,0.2468]
\subset\mathbb R^{1\times2}.
$
For the finite controller space, we consider
$L=10$ fixed candidate controllers,
with a uniform prior over the candidates.
For the infinite controller space, we use a
continuous uniform prior over the same interval
and learn a truncated-Gaussian posterior using
the zeroth-order method in Algorithm~4.
The finite posterior is learned using Algorithm~1.
Both methods use the same cumulative number of
training trajectories, and their expected costs
are estimated using 5000 independent test trajectories.

\begin{figure}[t]
    \centering
    \includegraphics[width=\columnwidth]
    {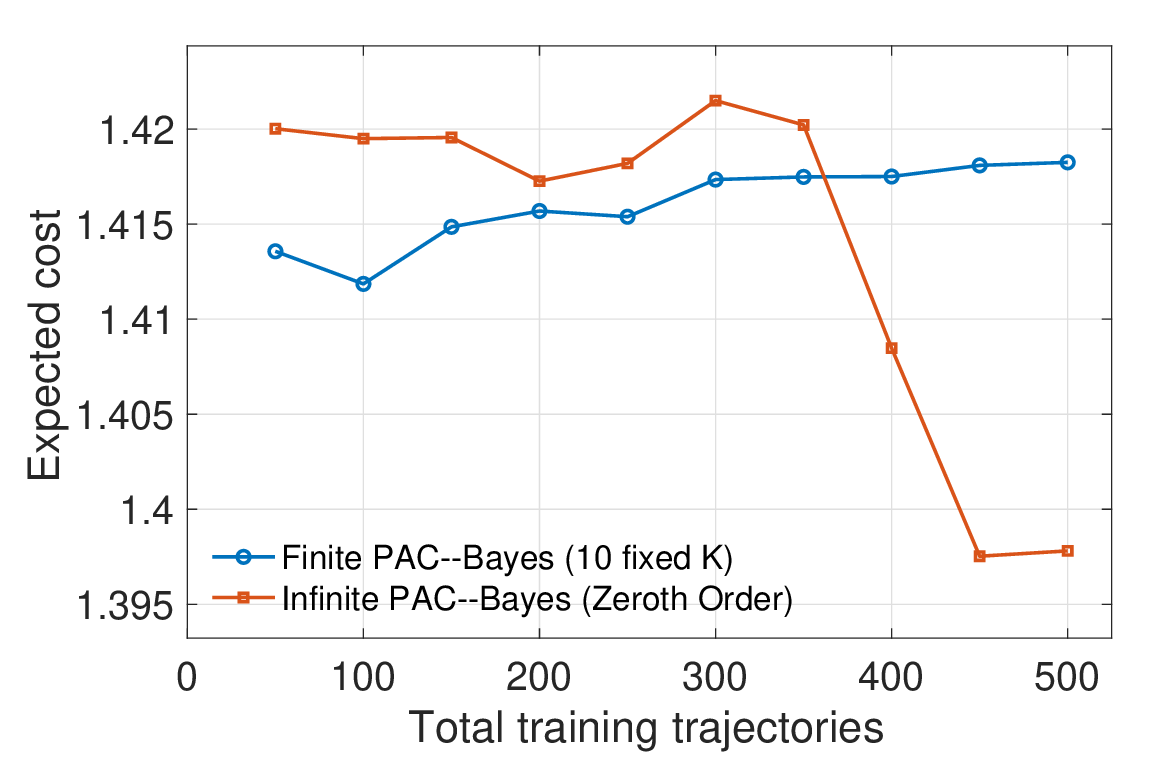}
    \caption{\footnotesize Comparison of finite and infinite
    PAC--Bayes controller learning under the same
    total number of training trajectories.}
    \label{fig:finite_infinite}
\end{figure}
Fig.~\ref{fig:finite_infinite} compares the two
methods as the total number of training trajectories
increases.
The finite method achieves a relatively low cost
with fewer samples, since it only needs to learn
the posterior probabilities over a fixed set of
candidate controllers. However, its performance
is limited by the selected candidates, which may
not include the best-performing controller.
In contrast, the infinite method is not restricted
to these finite candidates and can explore the
continuous controller space.
Nevertheless, it requires more trajectories to
estimate the descent directions through zeroth-order
optimization.
As shown in Fig.~\ref{fig:finite_infinite},
the infinite method initially exhibits a higher
cost but achieves a lower cost after additional
training trajectories.
The fluctuations in the estimated expected costs
are partly due to stochastic learning and the
sampling of controllers and test trajectories.
Despite these fluctuations, the results illustrate
the tradeoff between the sample efficiency of
finite controller learning and the greater
flexibility of infinite controller spaces.

\section{Simplified algorithm for time-varying control system}
\label{sec:simplified-alg}
Algorithms~\ref{alg:PAC-Bayes controller learning for time-invariant linear discrete-time system-finite}
and~\ref{alg:PAC-Bayes controller learning for time-invariant linear discrete-time system-infinite}
provide PAC-Bayes learning procedures for finite and infinite controller
spaces, respectively. We now present a simplified version of this approach for
time-varying control systems.

When these algorithms are directly applied to time-varying systems, the controller is represented as a sequence
$
K=(K(0),K(1),\ldots,K(T-1)),
$
which significantly enlarges the effective controller space. 
In this case, the learning problem becomes substantially more challenging, since the controller sequence must be selected jointly over the entire horizon.

We observe that the sample complexity of Algorithm~\ref{alg:PAC-Bayes controller learning for time-invariant linear discrete-time system-finite} 
scales as $O(nL)$.
As shown in Section~\ref{sec:problem-formulaiton} (Case 1), $L$ denotes the cardinality of the controller space $\mathcal{K}$, that is
$L = |\mathcal{K}| = \prod_{t=0}^{T-1} L_t .$
Hence, the number of candidate controllers increases exponentially with the time horizon $T$. 
As a result, Algorithm~\ref{alg:PAC-Bayes controller learning for time-invariant linear discrete-time system-finite} 
becomes computationally demanding for long-horizon problems and is therefore primarily suitable for short-horizon settings.

A similar computational challenge is present for Algorithm~\ref{alg:PAC-Bayes controller learning for time-invariant linear discrete-time system-infinite}, as the dimensionality of the controller parameters grows linearly with the horizon.

To address this challenge, we introduce a simplified learning scheme for time-varying controllers. 
Rather than learning a joint distribution over the entire controller sequence, we decompose the learning process across time and sequentially determine the marginal distributions $\{P_{K(t)}\}_{t=0}^{T-1}$.
Specifically, at stage $t$, the distribution $P_{K(t)}$ is learned while keeping the previously obtained distributions $\{P_{K(s)}\}_{s=0}^{t-1}$ fixed. 
Equivalently, $P_{K(t)}$ is learned as a conditional distribution given the randomized controllers in earlier stages. 

From a computational perspective, this structure reduces the effective search
space at each stage: instead of optimizing over the full Cartesian product of
controllers, it only considers the candidate controllers for the current time
step. Hence, the complexity grows approximately linearly with the horizon
length rather than exponentially. This gives a scalable implementation for both
finite and infinite controller spaces, avoiding exponential enumeration in the
finite case and reducing the stochastic optimization dimension in the infinite
case.

The complete procedure is summarized in Algorithm~\ref{alg:sequential-finite}.
\begin{algorithm}[t]
\caption{Simplified PAC--Bayes learning of
$\{P_{K(t)}\}_{t=0}^{T-1}$}
\label{alg:sequential-finite}
\begin{algorithmic}[1]
  \State \textbf{Inputs:}
  \State Horizon $T$; for each $t=0,\dots,T-1$,
  a trajectory dataset
  $\mathcal S_t=\{X^{(i)}_{K_j}\}_{j=1,\dots,L_t}^{i=1,\dots,n}$,
  generated while keeping previously learned
  $\{P_{K(\tau)}\}_{\tau=0}^{t-1}$ fixed (for $t\ge1$);
  confidence parameter $\delta\in(0,1)$;
  priors $\{P_{0,K(t)}\}_{t=0}^{T-1}$;
  finite set $\Gamma$.

  \State \textbf{Sequential learning over $t$:}
  \For{$t=0,1,\dots,T-1$}

    \State Form
    $P_{0:t-1}=\bigotimes_{\tau=0}^{t-1}P_{K(\tau)}$.

    \State Compute $B_{\mathrm{cost},t}$
    as in~\eqref{eq:Bcost}.

    \State Define $\tilde C_t(P)$ using $\mathcal S_t$
    (same functional form as $\tilde C(\cdot)$
    in Algorithm~\ref{alg:PAC-Bayes controller learning for time-invariant linear discrete-time system-finite}).

    \For{$\lambda\in\Gamma$}
      \State Compute
      \[
      \begin{aligned}
      &P_{K(t),\lambda}\in\arg\min_P
      \Big[\tilde C_t(P)\\
      &\quad+\frac{\lambda B_{\mathrm{cost},t}^{2}}{8n}
      +\frac{\mathrm{KL}(P\Vert P_{0,K(t)})
      +\ln\frac{\operatorname{card}(\Gamma)}{\delta}}
      {\lambda}\Big].
      \end{aligned}
      \]
    \EndFor

    \State Select
    \[
    \begin{aligned}
    &\lambda_t^\star\in\arg\min_{\lambda\in\Gamma}
    \Big[\tilde C_t(P_{K(t),\lambda})\\
    &\quad+\frac{\lambda B_{\mathrm{cost},t}^{2}}{8n}+\frac{
    \mathrm{KL}(P_{K(t),\lambda}\Vert P_{0,K(t)})
    +\ln\frac{\operatorname{card}(\Gamma)}{\delta}}
    {\lambda}\Big].
    \end{aligned}
    \]

    \State Set
    $P_{K(t)}\gets P_{K(t),\lambda_t^\star}$.

  \EndFor

  \State \textbf{Output:}
  $\{(\lambda_t^\star,P_{K(t)})\}_{t=0}^{T-1}$.
\end{algorithmic}
\end{algorithm}
Compared with Algorithm~\ref{alg:PAC-Bayes controller learning for time-invariant linear discrete-time system-finite}, the proposed simplified procedure reduces the sample complexity from $O(nL)$, where $L=\prod_{t=0}^{T-1}L_t$, to
\begin{equation*}
O\!\left(n\sum_{t=0}^{T-1} L_t\right),
\end{equation*}
since each stage only requires learning over a controller set of size $L_t$. 
This removes the exponential dependence on the horizon $T$.

It should be emphasized, however, that the posterior learned by Algorithm~\ref{alg:sequential-finite} is not equivalent to that obtained in Algorithm~\ref{alg:PAC-Bayes controller learning for time-invariant linear discrete-time system-finite}. 
While Algorithm~\ref{alg:PAC-Bayes controller learning for time-invariant linear discrete-time system-finite} learns a single distribution over the full controller sequence in the joint space $\prod_{t=0}^{T-1}\mathcal K_t$, the sequential scheme determines the marginal distributions stage by stage under a structural restriction. 
Although the resulting posterior differs from that obtained by joint optimization, the structured formulation enables efficient learning while retaining a rigorous PAC-Bayesian performance guarantee at each stage.

The same idea also applies to the infinite controller space setting. The outer
stage-by-stage structure remains unchanged: at each stage $t$, the previously
learned distributions are kept fixed while the distribution of the current
controller is updated. The only difference is the stage-wise learning
subroutine. Instead of selecting $K(t)$ from a finite candidate set, we use a
parameterized continuous distribution $P_{\theta_t}$ over $K(t)$ and optimize
$\theta_t$ using the stochastic procedure in
Algorithm~\ref{alg:PAC-Bayes controller learning for time-invariant linear discrete-time system-infinite}.
Thus, the finite stage-wise minimization is replaced by Monte Carlo estimation
and stochastic updates of $\theta_t$.

\subsection{Comparison with least-squares-based control}
\label{subsec:comparison-ls}

As a baseline method, we consider a two-step procedure based on least-squares identification and local LQG design. The purpose of this baseline is to compare the proposed PAC--Bayes learning method with a standard model-based approach.

First, an estimated time-varying linear model is obtained from trajectory data. 
Consider the system Eqs.~\eqref{eq:x-Ax-Bu-w}--\eqref{eq:u-kx}.
Using the collected transition data ${x_t^{(i)},u_t^{(i)}}, i=1,\cdots,nL$, we estimate $A_t$ and $B_t$ by solving a least-squares problem:
\begin{equation*}
(\hat A_t,\hat B_t)
\in
\arg\min_{A,B}
\sum_{i=1}^{nL}
\left|
x_{t+1}^{(i)} - A x_t^{(i)} - B u_t^{(i)}
\right|_2^2 .
\end{equation*}
This gives one estimated model pair $(\hat A_t,\hat B_t)$ for each stage $t$.

After the model has been estimated, we compute a local LQG feedback gain for each time step. Specifically, for a given stage $t$, we consider the one-step quadratic objective
\begin{equation*}
\min_{u_t}
\ x_t^\top Q x_t
+ u_t^\top R u_t
+ x_{t+1}^\top P_{\rm next} x_{t+1},
\end{equation*}
subject to
\begin{equation*}
x_{t+1} = \hat A_t x_t + \hat B_t u_t .
\end{equation*}
Since the term $x_t^\top Q x_t$ does not depend on $u_t$, the minimizing control input is linear in the state. Writing $u_t = K_t x_t$, the corresponding feedback gain is
\begin{equation*}
K_t
=
-
\left(
R + \hat B_t^\top P_{\rm next} \hat B_t
\right)^{-1}
\hat B_t^\top P_{\rm next} \hat A_t .
\end{equation*}
In the numerical experiments, $P_{\rm next}$ is chosen as the terminal cost matrix $Q_T$.

This baseline is stage-wise and local: the gain $K_t$ is computed only from the current estimated pair $(\hat A_t,\hat B_t)$. It does not perform a full backward Riccati recursion over the entire estimated sequence $(\hat A_1,\hat B_1),\ldots,(\hat A_T,\hat B_T)$. Therefore, it provides a simple model-based comparison for the proposed stage-wise PAC--Bayes method.
\subsection{Numerical Experiment}

\textbf{Example 4} (Comparison with least-squares-based control) The results illustrate the potential advantage of the
proposed method under asymmetric parameter uncertainty,
rather than suggesting its universal superiority over
least-squares-based control.
We compare the proposed simplified PAC--Bayes learning
algorithm with a least-squares (LS) identification method
followed by local LQG design.
We consider a time-varying system with
$d_x=3$, $d_u=2$, $x_0=0$, $Q=Q_T=I_3$,
and $R=0.1I_2$.
The entries of $A(t)$ and $B(t)$ follow right-skewed
Beta distributions, given by
$
A_{ij}(t)=0.37+0.10Z^A_{ij,t},$ $
B_{ij}(t)=-0.20+1.50Z^B_{ij,t},
$
where
$Z^A_{ij,t},Z^B_{ij,t}\sim\operatorname{Beta}(0.12,0.30)$
are independent.
The system matrices are independently sampled at each
time step and for each trajectory.
The Beta distribution is strongly right-skewed, with
a mean of approximately $0.286$ and a median of
approximately $0.034$.
In particular, the entries of $B(t)$ have a positive
mean but a negative median.
The process noise is Gaussian with independent
coordinates and standard deviation $\sigma_w=0.25$.
For simplified PAC--Bayes learning, the initial
controller box is $[-0.5,-0.2]^{2\times3}$.
At each stage, a Cartesian grid with two points per
controller entry is constructed, giving $L_t=64$
candidate controllers.
The data-dependent prior is constructed using
Algorithms~2--3, with $n_0=10$ independent pilot
trajectories per controller, $\lambda_0=0.05$,
and refinement tolerance $0.2$.
The posterior distribution at each stage is then
learned using the simplified algorithm
and the PAC--Bayes bound in Theorem~1.
We set the total confidence parameter to $0.05$,
allocated equally across the $T$ stages.
The candidate set $\Omega$ contains 721 logarithmically
spaced values from $10^{-210}$ to $10^2$,
and the admissible set $\Gamma$ is determined
by Theorem~1 at each stage.

For comparison, the LS-based method estimates
the time-varying system matrices and computes
the corresponding local LQG gains as described
in Section~\ref{subsec:comparison-ls}.
To ensure a fair comparison, LS uses all trajectories
generated during the PAC--Bayes prior and posterior
learning stages, without collecting additional data.
We consider $T\in\{20,30,40,50\}$ with $n=20$ posterior-training trajectories per
controller.

\begin{figure}[htbp]
  \centering
  \includegraphics[width=0.48\textwidth]
  {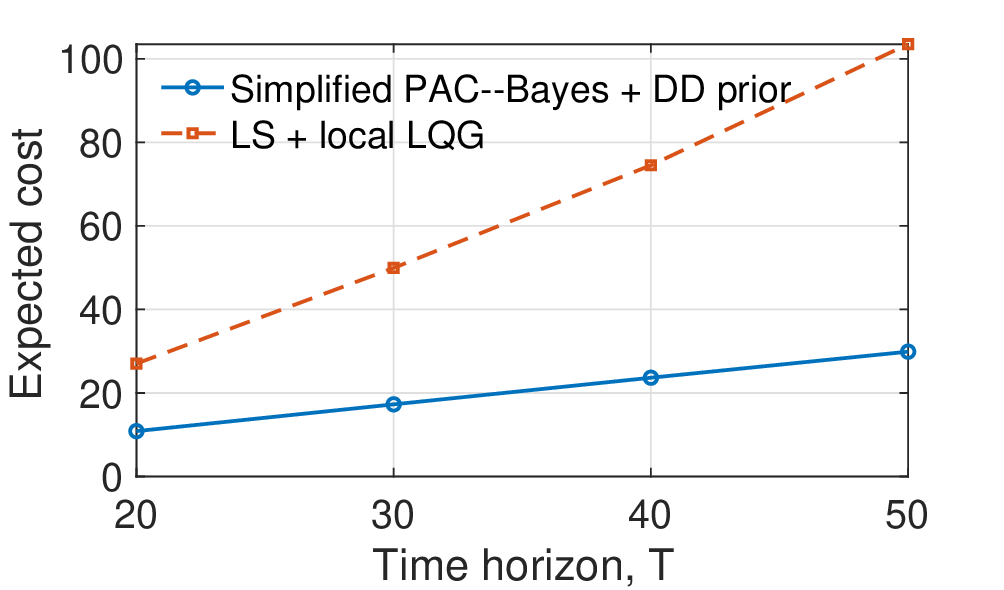}
  \caption{\footnotesize
  Comparison of simplified PAC--Bayes learning
(Algorithm~\ref{alg:sequential-finite}) with
a data-dependent prior and LS-based local LQG
under right-skewed system uncertainty.
The horizontal axis gives the time horizon $T$.
  }
  \label{fig:ex4_T}
\end{figure}

Fig.~\ref{fig:ex4_T} shows that sequential PAC--Bayes achieves lower expected costs than LS-based local LQG, with a widening gap as $T$ increases. Under right-skewed parameter uncertainty, rare large parameter values can bias the LS estimate toward the upper tail, resulting in a controller that performs poorly for more typical system realizations. This effect may become more pronounced over longer horizons. In contrast, sequential PAC--Bayes learns a controller distribution directly from trajectory costs and refines its prior using previous data, leading to better performance under parameter uncertainty.

\section{Conclusion}
\label{sec:conclusion}
This paper develops a PAC--Bayes framework for learning
controllers for unknown linear systems directly
from trajectory data. We establish performance bounds for
both finite and infinite controller spaces that accommodate
unbounded quadratic costs.
Based on these bounds, we develop learning algorithms
for both time-invariant and time-varying controllers,
together with a data-dependent prior construction and
a simplified sequential learning algorithm.
Numerical examples demonstrate the effectiveness of
the proposed methods and illustrate the trade-off between
finite and infinite controller spaces.

Future work will investigate tighter performance bounds,
more sample-efficient learning algorithms, and extensions
to nonlinear systems.
\appendices

\section{Derivation of the Diagonal-Term MGF}
\label{app:proof-1}

We consider $w(i)^\top H_iw(i)$ for a fixed controller $K$
and a fixed realization of $(A,B)$. The matrix $H_i$ is
therefore deterministic, and all expectations below are
over the disturbance $w(i)$.

Using the spectral decomposition
$H_i=U_i\Lambda_iU_i^\top$, where
$\Lambda_i=\operatorname{diag}(\mu_1,\ldots,\mu_{d_x})$
and $\mu_j\ge0$, define $\tilde w(i):=U_i^\top w(i)$.
Then
\begin{equation*}
w(i)^\top H_iw(i)
=\sum_{j=1}^{d_x}\mu_j\tilde w_j(i)^2.
\end{equation*}
Since the original disturbance coordinates are independent,
zero-mean, and $\sigma_w^2$-sub-Gaussian, for every unit
vector $v\in\mathbb R^{d_x}$,
\begin{equation*}
\mathbb E_W e^{u v^\top\tilde w(i)}
=\mathbb E_W e^{u(U_iv)^\top w(i)}
\le\exp\!\left(\frac{u^2\sigma_w^2}{2}\right).
\end{equation*}
Thus, each $\tilde w_j(i)$ is itself
$\sigma_w^2$-sub-Gaussian. Applying the MGF bound for squared sub-Gaussian
random variables in~\cite[Appendix B]{honorio}, we obtain
\begin{equation*}\label{eq:appendix-eigen-scalar-mgf}
\mathbb E_W e^{u(\mathbb E_W[\tilde w_j(i)^2]
-\tilde w_j(i)^2)}
\le\exp(16u^2\sigma_w^4),\quad
0\le u\le\frac{1}{4\sigma_w^2}.
\end{equation*}

Although every rotated coordinate is sub-Gaussian,
the coordinates of $\tilde w(i)$ need not be independent.
Therefore, we combine their MGFs by H\"older's inequality
rather than multiplying them directly.
If $\operatorname{tr}(H_i)=0$, then $H_i=0$ and
\eqref{eq:proof-1} holds trivially.
Otherwise, for each positive eigenvalue define
$\alpha_j:=\mu_j/\operatorname{tr}(H_i)$.
Then $\alpha_j>0$ and $\sum_{\mu_j>0}\alpha_j=1$.
Using weighted H\"older's inequality,
\begin{align*}
&\mathbb E_W\exp\!\left(s\sum_{j=1}^{d_x}\mu_j
(\mathbb E_W[\tilde w_j(i)^2]-\tilde w_j(i)^2)\right)\\
&\quad\le\prod_{\mu_j>0}\Bigl(\mathbb E_W\exp\!\bigl(
 s\operatorname{tr}(H_i)\times(\mathbb E_W[\tilde w_j(i)^2]
-\tilde w_j(i)^2)\bigr)\Bigr)^{\alpha_j}\\
&\quad\le\exp\!\left(16s^2\sigma_w^4
[\operatorname{tr}(H_i)]^2\right),
\end{align*}
where the second inequality follows from
\eqref{eq:appendix-eigen-scalar-mgf} provided
\[
0\le s\operatorname{tr}(H_i)\le\frac{1}{4\sigma_w^2}.
\]
The centered quadratic form on the left is precisely
$\mathbb E_W[w(i)^\top H_iw(i)]-w(i)^\top H_iw(i)$.
This proves~\eqref{eq:proof-1} without assuming independence
of the rotated coordinates.

We next derive the deterministic trace estimate
\eqref{eq:trace-H-improved}. From the entry-wise bounds,
\begin{align*}
\|M_t\|_F&\le\|A(t)\|_F+\|B(t)\|_F\|K(t)\|\\
&\le\rho_A+\rho_B\|K(t)\|\le\rho_M(K).
\end{align*}
For $t=i+1$, the matrix product in $D_{t,ii}$ is the
identity, so $\operatorname{tr}(D_{i+1,ii})=
\operatorname{tr}(Z_{i+1})$.
For $t\ge i+2$, submultiplicativity gives
\begin{equation*}
\|M_{t-1}\cdots M_{i+1}\|_F
\le\Bigl(\prod_{\ell=i+2}^{t-1}\|M_\ell\|\Bigr)
\|M_{i+1}\|_F\le\rho_M(K)^{t-i-1}.
\end{equation*}
Since $Z_t\succeq0$,
\begin{equation*}
\operatorname{tr}(D_{t,ii})
\le\|Z_t\|\|M_{t-1}\cdots M_{i+1}\|_F^2
\le\|Z_t\|\rho_M(K)^{2(t-i-1)}.
\end{equation*}
Summing over $t=i+1,\ldots,T$ proves
$\operatorname{tr}(H_i)\le\tau_i(K)$.
The bound is deterministic, even when $A,B$ are random.

For fixed $(A,B)$, the matrices $H_i$ are deterministic
and the disturbance vectors $w(i)$ are independent across
time. Consequently, the MGFs of the diagonal terms
corresponding to different $i$ can be multiplied,
yielding~\eqref{eq:MGF-diagonal-sum}.

\section{Derivation of the Cross-Term MGF}
\label{app:proof-2}

We now consider all cross terms jointly. For a fixed controller $K$ and realization of $(A,B)$, the matrices $H_{ij}$ are deterministic. Since the disturbances are independent and zero-mean,
\[
\mathbb E_W[w(i)^\top H_{ij}w(j)]=0,
\qquad i<j.
\]
However, different cross terms may share the same disturbance. Therefore, their MGFs cannot be multiplied as if the terms were independent.

As in the proof of the theorem, set $H_{ji}:=H_{ij}^\top$ for $i<j$. Independently of the disturbances, construct a random subset $\mathcal I$ of $\{0,\dots,T-1\}$ by assigning each time index to $\mathcal I$ with probability $1/2$. For a fixed disturbance realization, each pair $\{i,j\}$ is separated by this partition with probability $1/2$. Moreover,
$w(j)^\top H_{ji}w(i)=w(i)^\top H_{ij}w(j)$.
Consequently,
\begin{equation*}
-2\sum_{0\le i<j\le T-1}w(i)^\top H_{ij}w(j)
=\mathbb E_{\mathcal I}\left[-4\sum_{i\in\mathcal I,\,j\notin\mathcal I}
 w(i)^\top H_{ij}w(j)\right].
\end{equation*}
By Jensen's inequality,
\begin{align}
&\mathbb E_W\exp\!\left(-2s\sum_{i<j}w(i)^\top H_{ij}w(j)\right)
\notag\\
&\quad\le\mathbb E_{\mathcal I}\mathbb E_W\exp\!\left(
-4s\sum_{i\in\mathcal I,\,j\notin\mathcal I}
 w(i)^\top H_{ij}w(j)\right).
\label{eq:appendix-cross-jensen}
\end{align}

For a fixed partition, let $W_{\mathcal I}$ and $W_{\mathcal I^c}$ be the stacked disturbance vectors with indices in $\mathcal I$ and its complement, respectively, and let $H_{\mathcal I,\mathcal I^c}$ be the corresponding block matrix, as defined in the main proof. The two vectors have independent scalar coordinates and are independent of each other. Conditioning on $W_{\mathcal I}$ and applying the sub-Gaussian MGF inequality to the coordinates of $W_{\mathcal I^c}$ yields
\begin{equation*}
\mathbb E_{W_{\mathcal I^c}}
 e^{-4sW_{\mathcal I}^\top H_{\mathcal I,\mathcal I^c}W_{\mathcal I^c}}
\le\exp\!\left(
8s^2\sigma_w^2\|H_{\mathcal I,\mathcal I^c}^\top W_{\mathcal I}\|^2\right).
\end{equation*}

To bound the remaining expectation, introduce an independent standard Gaussian vector $g$ with the same dimension as $W_{\mathcal I^c}$. The Gaussian identity
\[
e^{a\|v\|^2}=\mathbb E_g e^{\sqrt{2a}\,g^\top v},
\qquad a\ge0,
\]
then gives
\begin{align*}
&\mathbb E_{W_{\mathcal I}}
 e^{8s^2\sigma_w^2\|H_{\mathcal I,\mathcal I^c}^\top W_{\mathcal I}\|^2}=\mathbb E_g\mathbb E_{W_{\mathcal I}}
 e^{4s\sigma_w g^\top H_{\mathcal I,\mathcal I^c}^\top W_{\mathcal I}}\\
&\quad\le\mathbb E_g
 e^{8s^2\sigma_w^4\|H_{\mathcal I,\mathcal I^c}g\|^2}.
\end{align*}
Since $g$ is standard Gaussian,
\begin{equation*}
\mathbb E_g
 e^{8s^2\sigma_w^4\|H_{\mathcal I,\mathcal I^c}g\|^2}=\det\!\left(I-16s^2\sigma_w^4
H_{\mathcal I,\mathcal I^c}^\top
H_{\mathcal I,\mathcal I^c}\right)^{-1/2}.
\end{equation*}
This identity is valid when the matrix inside the determinant is positive definite. If
\[
16s^2\sigma_w^4\|H_{\mathcal I,\mathcal I^c}\|^2\le\frac12,
\]
we can apply $-\log(1-u)\le2u$ for $0\le u\le1/2$ to its eigenvalues. Hence,
\begin{equation*}
\det\!\left(I-16s^2\sigma_w^4
H_{\mathcal I,\mathcal I^c}^\top
H_{\mathcal I,\mathcal I^c}\right)^{-1/2}\le\exp\!\left(
16s^2\sigma_w^4\|H_{\mathcal I,\mathcal I^c}\|_F^2
\right).
\end{equation*}
The blocks in $H_{\mathcal I,\mathcal I^c}$ correspond to distinct unordered pairs, so
\[
\|H_{\mathcal I,\mathcal I^c}\|_F^2
\le\sum_{0\le i<j\le T-1}\|H_{ij}\|_F^2.
\]
Substituting these estimates into~\eqref{eq:appendix-cross-jensen} yields
\begin{align*}
&\mathbb E_W\exp\!\left(-2s\sum_{0\le i<j\le T-1}
 w(i)^\top H_{ij}w(j)\right)\\
&\quad\le\exp\!\left(
16s^2\sigma_w^4\sum_{0\le i<j\le T-1}\|H_{ij}\|_F^2
\right),
\end{align*}
for
\[
0\le s\le\frac{1}{4\sqrt2\,\sigma_w^2
\sup_{\mathcal I}\|H_{\mathcal I,\mathcal I^c}\|}.
\]
This is precisely~\eqref{eq:proof-2}.

The admissible range can be bounded directly by the block
Frobenius norm, because no unordered pair appears more than
once in $H_{\mathcal I,\mathcal I^c}$:
\begin{equation*}
\|H_{\mathcal I,\mathcal I^c}\|^2
\le\|H_{\mathcal I,\mathcal I^c}\|_F^2
\le\sum_{i<j}\|H_{ij}\|_F^2
\le\rho_Z(K)^2\sum_{i<j}s_{ij}(K)^2.
\end{equation*}
This gives the deterministic admissible range used after
\eqref{eq:proof-2} in the theorem proof.

For $i<j$, the product $M_{t-1}\cdots M_{i+1}$
contains at least one matrix. As in Appendix~\ref{app:proof-1},
its Frobenius norm is at most $\rho_M(K)^{t-i-1}$.
Thus, for every $t\ge j+1$,
\begin{align*}
\|D_{t,ij}\|_F
&\le\|M_{t-1}\cdots M_{i+1}\|_F\,\|Z_t\| \times\|M_{t-1}\cdots M_{j+1}\|\\
&\le\rho_Z(K)\rho_M(K)^{2t-i-j-2}.
\end{align*}
Summing over $t$ gives
$\|H_{ij}\|_F\le\rho_Z(K)s_{ij}(K)$,
which is~\eqref{eq:H-cross-corrected}.

\bibliographystyle{IEEEtran}
\bibliography{references}

\begin{IEEEbiographynophoto}{Yujia Luo}
received her B.S. and B.Econ. degrees from Chongqing University,
China, in 2020, and her M.S. degree (with distinction) from
the University of Melbourne, Australia, in 2023.
She is currently pursuing the Ph.D. degree with the
Department of Electrical and Electronic Engineering
at the University of Melbourne.
\end{IEEEbiographynophoto}
\vspace{-1.5\baselineskip}
\begin{IEEEbiographynophoto}{Ye Pu}
received her B.S. degree from Shanghai Jiao Tong University, China, in 2008,  her M.S. degree from the Technical University Berlin, Germany, in 2011, and her PhD degree from the Swiss Federal Institute of Technology in Lausanne (EPFL), Switzerland, in 2016, respectively. From 2016 to 2018, she was a postdoctoral researcher at the University of California at Berkeley, USA. Ye is currently a  Senior Lecturer (Assistant Professor) at the University of Melbourne. She was an ARC Discovery Early Career Researcher Award Fellow from 2022 to 2025.
\end{IEEEbiographynophoto}
\vspace{-1.5\baselineskip}
\begin{IEEEbiographynophoto}{Jonathan H. Manton}
holds a Distinguished Chair at the University of
Melbourne with the title Future Generation Professor. He is a Fellow
of the Australian Mathematical Society (FAustMS) and a Fellow of the
Institute of Electrical and Electronics Engineers (FIEEE). Currently
he is a Committee Member of the IEEE Machine Learning for Signal
Processing (MLSP) Technical Committee. His principal fields of
interest are Mathematical Systems Theory (including Signal Processing
and Optimisation), Geometry and Topology (Differential and Algebraic),
and Learning and Computation (including Systems Biology, Systems
Neuroscience and Machine Learning).
\end{IEEEbiographynophoto}
\vspace{-1.5\baselineskip}
\begin{IEEEbiographynophoto}{Jingge Zhu}
(Senior Member, IEEE) received the B.S. and M.S. degrees
in electrical engineering from Shanghai Jiao Tong University,
Shanghai, China, the Dipl.Ing. degree in technische informatik
from the Technische Universit\"{a}t Berlin, Berlin, Germany,
and the Doctorat\`{e}s Sciences degree from the
\'{E}cole Polytechnique F\'{e}d\'{e}rale (EPFL), Lausanne,
Switzerland. He was a Post-Doctoral Researcher with the
University of California at Berkeley. He is currently a
Senior Lecturer with The University of Melbourne, Australia.
His research interests include information theory with
applications in communication systems and machine learning.
He received the Discovery Early Career Research Award (DECRA)
from the Australian Research Council in 2021, the IEEE Heinrich
Hertz Award for Best Communications Letters in 2013, the Early
Post-Doctoral Mobility Fellowship from the Swiss National
Science Foundation in 2015, and the Chinese Government Award
for Outstanding Students Abroad in 2016.
\end{IEEEbiographynophoto}
\end{document}